\documentclass[12pt]{article}

\newcommand{\blind}{0}

\usepackage{amsmath,amssymb,amsthm}
\usepackage{mathtools}
\usepackage[authoryear,round]{natbib}
\providecommand{\harvardurl}[1]{\url{#1}} 
\usepackage{graphicx}
\usepackage{booktabs}
\usepackage{array}
\usepackage{microtype}
\usepackage{xcolor}
\usepackage{algorithm}
\usepackage{algpseudocode}
\usepackage{caption}
\usepackage[colorlinks=true,linkcolor=blue!55!black,citecolor=blue!55!black,
            urlcolor=blue!55!black]{hyperref}
\newcounter{result}[section]

\theoremstyle{plain}
\newtheorem{theorem}[result]{Theorem}
\newtheorem{proposition}[result]{Proposition}
\newtheorem{lemma}[result]{Lemma}
\newtheorem{corollary}[result]{Corollary}

\theoremstyle{definition}
\newtheorem{definition}[result]{Definition}
\newtheorem{remark}[result]{Remark}

\DeclareMathOperator{\Var}{Var}
\DeclareMathOperator{\Cov}{Cov}

\newcommand{\R}{\mathbb{R}}
\newcommand{\E}{\mathbb{E}}

\newcommand{\sph}{\mathbb{S}^{p-1}}
\newcommand{\Ecal}{\mathcal{E}}

\newcommand{\SW}{\mathrm{SW}}

\newcommand{\papertitle}{Certified Optimal Designs for Randomized Projection Estimators}

\begin{document}

\def\spacingset#1{\renewcommand{\baselinestretch}%
{#1}\small\normalsize} \spacingset{1}

\if0\blind
{
  \title{\bf \papertitle}
  \author{Sherry Ni\thanks{Corresponding author.}\hspace{.2cm}\\
    School of Data Science and Analytics, Kennesaw State University\\
    {\tt sni@kennesaw.edu}\\
    and \\
    Xiaoming Huo \\
    H.\ Milton Stewart School of Industrial and Systems Engineering,\\
    Georgia Institute of Technology\\
    {\tt huo@gatech.edu}}
  \date{}
  \maketitle
} \fi

\if1\blind
{
  \bigskip
  \bigskip
  \bigskip
  \begin{center}
    {\LARGE\bf \papertitle}
  \end{center}
  \medskip
} \fi

\bigskip
\begin{abstract}
The energy distance and the sliced Wasserstein distance both measure how far
apart two multivariate distributions are, and both are averages, over all
directions, of a distance between the one-dimensional projections of the two
distributions. Computed directly from two samples of size $m$ in dimension
$p$, the energy distance costs $O(m^2p)$ operations, whereas in one dimension
either distance costs only $O(m\log m)$. In practice, both are
approximated by an average over $n$ directions. We rotate the set of
directions uniformly at random before the data are projected, which makes the
estimator unbiased for the average over all directions, whichever directions
are used; its variance is then a known sum over pairs of directions. We
contribute two things. First, we give pre-computed sets of directions
(designs) that minimize this variance. Second, we give a lower bound on the
variance that any $n$ directions can achieve, computed by linear programming, which certifies how
close to optimal each design is. For each distance between two sample
points, and for the sliced Wasserstein distance between a distribution and a
shifted copy of it, the variance does not depend on the data, so the designs
and the bound hold for every data set; for the energy distance, a
combination of many such distances, they minimize a bound on its variance.

We release a library of 99 designs with
$2\le p\le50$, each certified to estimate a distance with variance within a
factor of $1.16$ of the smallest possible. To use it, one looks up the design for the required
$n$ and $p$, rotates it at random, and computes the statistic along its
directions. In a two-sample energy test, matching the power of the library
designs takes about three times as many random directions. On pulsar survey
data, eight library directions estimate the energy distance between pulsars
and noise with a quarter of the error of eight random ones.
\end{abstract}

\noindent%
\vfill

\newpage
\spacingset{1} 

\section{Introduction}
\label{sec:intro}

\subsection{Motivation: two distances that are averages over directions}
\label{sec:motivation}

The energy distance and the sliced Wasserstein distance, two widely used
measures of how far apart two multivariate distributions are, are both
averages over directions of a distance between one-dimensional
distributions. Let $F$ and $G$ be probability distributions on $\R^p$, where
$p\ge1$ is the dimension of the data, and write $\|\cdot\|$ for the
Euclidean norm and $u^\top v$ for the inner product of $u,v\in\R^p$. Let
$\sph=\{u\in\R^p:\|u\|=1\}$ be the unit sphere; we call its elements
\emph{directions}. Let $\sigma$ be the uniform (normalized surface) measure on
the sphere. For a direction $u$, let $F^{(u)}$ denote the distribution of the
projection $u^\top X$ when $X\sim F$, and define $G^{(u)}$ in the same way.

The energy distance \citep{szekely2004testing,baringhaus2004new} is an
average over directions by a classical identity. It is the basis of a family
of energy statistics that includes distance covariance
\citep{szekely2007measuring,szekely2013energy}, and it coincides with the
maximum mean discrepancy of kernel methods for a distance-induced kernel
\citep{gretton2012kernel,sejdinovic2013equivalence}. Let $X,X'\sim F$ and
$Y,Y'\sim G$ be mutually independent random vectors, and write $\E$ for
expectation. The energy distance between $F$ and $G$ is
\begin{equation}
\label{eq:energy}
  \Ecal(F,G) \;=\; 2\,\E\|X-Y\| - \E\|X-X'\| - \E\|Y-Y'\| ,
\end{equation}
which is nonnegative and is zero exactly when $F=G$. The identity is
Cauchy's formula,
\begin{equation}
\label{eq:cauchy}
  \int_{\sph}\bigl|u^\top v\bigr|\,d\sigma(u) \;=\; \kappa_p\|v\|
  \quad\text{for every } v\in\R^p,
  \qquad
  \kappa_p=\frac{\Gamma(p/2)}{\sqrt\pi\,\Gamma(\tfrac{p+1}{2})},
\end{equation}
in which $\Gamma$ is the gamma function; $\kappa_1=1$, $\kappa_2=2/\pi$ and
$\kappa_p\sim\sqrt{2/(\pi p)}$ as $p\to\infty$. Applying \eqref{eq:cauchy}
to each of the three expectations in \eqref{eq:energy} gives
\begin{equation}
\label{eq:energyproj}
  \Ecal(F,G) \;=\; \frac{1}{\kappa_p}\int_{\sph}\Ecal\bigl(F^{(u)},G^{(u)}\bigr)\,d\sigma(u),
\end{equation}
where $\Ecal(F^{(u)},G^{(u)})$ is the energy distance between the two
projected distributions on the real line.

The sliced Wasserstein distance \citep{bonneel2015sliced} is an average over
directions by definition. For distributions $F_1$ and $F_2$ on the real line,
with quantile functions $F_1^{-1}$ and $F_2^{-1}$, the Wasserstein distance
of order $q\ge1$ is given by
$W_q^q(F_1,F_2)=\int_0^1|F_1^{-1}(t)-F_2^{-1}(t)|^q\,dt$. The sliced
Wasserstein distance of order $q$ between $F$ and $G$ is
\begin{equation}
\label{eq:swdef}
  \SW_q^q(F,G) \;=\; \int_{\sph}W_q^q\bigl(F^{(u)},G^{(u)}\bigr)\,d\sigma(u) .
\end{equation}
The Wasserstein distance is also defined between distributions on $\R^p$,
but between two samples of size $m$ it then requires solving a linear
program in $m^2$ variables; the sliced distance needs only one-dimensional
ones. Sliced distances began in imaging and generative modeling
\citep{bonneel2015sliced}, are part of standard software
\citep{flamary2021pot}, and are now studied and used in statistics: for
confidence intervals \citep{manole2022minimax}, two-sample testing
\citep{hu2025maxsliced}, estimation and concentration
theory \citep{nilesweed2022estimation}, feature screening
\citep{li2023scalable}, regression \citep{chen2026sliced} and the
summary of Bayesian mixture posteriors \citep{nguyen2026summarizing}.

On samples, both distances are expensive to compute directly in $p$
dimensions but cheap in one dimension, and that is why both are approximated
by averages over finitely many directions. Suppose we have samples
$X_1,\dots,X_m$ from $F$ and $Y_1,\dots,Y_m$ from $G$; the common size $m$
only lightens the notation. Replacing $F$ and $G$ by the empirical
distributions of the samples turns \eqref{eq:energy} into
\begin{equation}
\label{eq:energyhat}
  \widehat\Ecal_m \;=\;
  \frac{2}{m^2}\sum_{k=1}^{m}\sum_{\ell=1}^{m}\|X_k-Y_\ell\|
  \;-\; \frac{1}{m^2}\sum_{k=1}^{m}\sum_{\ell=1}^{m}\|X_k-X_\ell\|
  \;-\; \frac{1}{m^2}\sum_{k=1}^{m}\sum_{\ell=1}^{m}\|Y_k-Y_\ell\| .
\end{equation}
Each double sum has $m^2$ terms costing $O(p)$ each, so one evaluation costs
$O(m^2p)$. In one dimension, both distances can instead be computed from the
sorted samples. For real numbers $x_1,\dots,x_m$ sorted as
$x_{(1)}\le\dots\le x_{(m)}$, the sum over all pairs is a weighted sum of the
sorted values, $\sum_{k,\ell}|x_k-x_\ell|=2\sum_{r}(2r-m-1)\,x_{(r)}$, and
\citet{huo2016fast} and \citet{chaudhuri2019fast} give exact $O(m\log m)$
algorithms for the one-dimensional energy distance on this basis. The
Wasserstein distance between samples $x_1,\dots,x_m$ and $y_1,\dots,y_m$ on
the real line pairs the sorted values in order,
$W_q^q=\frac1m\sum_r|x_{(r)}-y_{(r)}|^q$. The identity
\eqref{eq:energyproj} holds for the empirical distributions as well,
\begin{equation}
\label{eq:projstat}
  \widehat\Ecal_m \;=\; \frac{1}{\kappa_p}\int_{\sph}\widehat\Ecal_m^{(u)}\,d\sigma(u),
\end{equation}
where $\widehat\Ecal_m^{(u)}$ is \eqref{eq:energyhat} computed from the
\emph{projected} samples $u^\top X_1,\dots,u^\top X_m$ and
$u^\top Y_1,\dots,u^\top Y_m$. Suppose we replace the integral in
\eqref{eq:projstat} or \eqref{eq:swdef} by an average over $n$ directions
$u_1,\dots,u_n\in\sph$. Projecting the samples onto each direction and
sorting them then costs $O(nm(p+\log m))$ in all, instead of $O(m^2p)$.
\citet{huang2022statistically} use random directions in this way for the
energy distance, and the sliced Wasserstein literature cited above
approximates \eqref{eq:swdef} in the same way, usually with random
directions. More broadly, averaging one-dimensional statistics over
directions is an established route to multivariate tests and dependence
measures \citep{zhu2017projection}.

\emph{Simulation model validation is an application in which the cost of the
statistic decides what can be done.} There the energy distance compares the
output of a real system with that of a candidate model, and a permutation
test recomputes it for a few hundred random relabelings of the pooled
sample, for every candidate model. Multivariate distances between
distributions have lately entered this literature
\citep{negahban2025bootstrap,negahban2026framework,ghasemloo2026clustering},
but there they are computed directly in $p$ dimensions, at cost $O(m^2p)$
(Section~\ref{sec:validation}).

In all of these settings the accuracy of the answer depends on where the $n$
directions are placed. That placement problem is the subject of this paper.

\subsection{The proposed method and its contributions}
\label{sec:overview}

We propose to approximate the average over all directions by a fixed set of
$n$ directions, called a \emph{design}, that is computed in advance to
minimize the variance and rotated at random before each use. The two
common alternatives both fall short. A fixed set of directions, used without
rotation, can leave a change in distribution undetectable: two different
distributions can have identical projections onto any given finite set of
directions \citep{cuesta2007sharp}. Independent uniform directions give an
unbiased estimate, but its variance falls only like $1/n$. A uniformly random
rotation of $\R^p$ makes every direction of the design uniform on the sphere,
so the estimator is unbiased whatever the design is. The rotation also keeps
the angles between the directions, so the design still governs the variance:
a sum, over pairs of directions, of a penalty that depends only on their
angle, by an identity known from quasi-Monte Carlo integration on the sphere
(Section~\ref{sec:estimator}). We show that for each distance $\|v\|$
between two sample points, and for the sliced Wasserstein distance between a
distribution and a translate (shifted copy) of it, the penalty does not
depend on the data, so one design per $(n,p)$, computed once in advance, is
optimal for all of them at once; for a statistic that combines many
distances, such as the energy distance, it minimizes a bound on the variance
(Section~\ref{sec:uniform}). We
compute such a design by gradient descent
(Sections~\ref{sec:objective}--\ref{sec:algorithm}). Because the problem is
nonconvex, a linear programming lower bound certifies each design: no design
of $n$ directions in $\R^p$ has a variance below it. The ratio of the achieved variance to the bound is a certified
optimality gap (Section~\ref{sec:certificate}); a ratio of one proves global
optimality.

\emph{For the sliced Wasserstein distance between other pairs of
distributions, the estimator stays unbiased with the same variance formula,
but the designs lose their guarantee of optimality.} The penalty then depends
on the unknown distributions, so neither the designs nor the lower bound
comes with a guarantee (Section~\ref{sec:certother}); in our experiments the
designs still reduce the variance by large factors (Section~\ref{sec:sliced}).

\emph{The library holds 99 designs for $2\le p\le50$, and a design costs no
more to use than the same number of random directions}
(Section~\ref{sec:library}). Thirty-five are numerical copies of
configurations proved optimal, and none has variance above $1.16$ times the smallest
possible. In a permutation test the
design affects only the power (the probability of detecting a real difference), never the level (the
probability of a false alarm; Proposition~\ref{prop:validity}). In a
two-sample test, matching the power of the library directions takes about
three times as many random ones (Section~\ref{sec:power}). In validating a
simulation model of a ten-station queue, ten library directions match about forty random ones and
make the test $32$ times cheaper than the exact one at $4000$ observations per
sample (Section~\ref{sec:validation}). On real pulsar survey data, eight
library directions estimate the distance between two populations with a
quarter of the error of eight random ones (Section~\ref{sec:realdata}).

\subsection{Relation to existing methods}
\label{sec:whyvariance}

\emph{Compared with independent random directions, the proposed estimator is
equally unbiased and equally cheap, and in every dimension we computed, its
variance for a single distance is about eight times smaller once $n\ge p$}
(Section~\ref{sec:ratio}). Random directions are the
default in both the statistical and the optimal-transport literature
\citep{huang2022statistically,nguyen2025introduction}.

\emph{The one earlier attempt to optimize the directions targets a worst-case
error; we replace it by the variance.} \citet{yu2020optimal} choose fixed
directions so that $C\sum_{i=1}^n|u_i^\top v|$, $C>0$, approximates $\|v\|$
uniformly well over $v$. Without a rotation, the projected statistic then
converges, as the samples grow, to a functional of a polyhedral norm (a norm
whose unit ball is a polytope), not to the statistic itself.

\emph{The sliced Wasserstein literature has proposed many sampling schemes,
but none comes with a lower bound on the variance.} The schemes include
orthogonally coupled directions \citep{rowland2019orthogonal}, control
variates \citep{nguyen2024control,leluc2024spherical}, quasi-Monte Carlo
point sets in three dimensions \citep{nguyen2024quasi} and repulsive point
processes \citep{petrovic2026repulsive}; \citet{sisouk2025guide} compare
them. For high dimension, that literature recommends a randomly rotated
orthonormal basis, whose variance \citet[Proposition~4]{petrovic2026repulsive}
derive. For the energy distance and related statistics, known results on
optimal configurations of lines imply that this choice is optimal for every
$n\le p$ (Section~\ref{sec:closedform}); we give designs with a lower bound
for every $n$.

\emph{Independently and concurrently, \citet{clement2026fast} use randomly
rotated spherical designs for sliced Wasserstein distances; this paper adds
the lower bound and the energy distance.} They derive the harmonic form of
the variance (Theorem~\ref{thm:transfer} below), compare rotated spherical
designs in $\R^3$ and $\R^7$ with the orthonormal basis, and minimize a
projective Riesz energy.

\emph{Earlier work chooses directions for polynomial exactness or by
surrogates for the variance; this paper minimizes the variance itself, and
that is what allows a lower bound to certify the result.} Randomly rotated
sets of directions were introduced for numerical integration in Bayesian
computation by \citet{monahan1997spherical} and \citet{genz1998stochastic},
who choose the set so that it integrates low-degree polynomials exactly.
\citet{teng2015spherical}, \citet{reid2023simplex},
\citet{lin2020demystifying} and \citet{hertrich2025fast} minimize,
respectively, an upper bound on the variance, a criterion for coupling $p$
directions, a repulsion between the directions and a worst-case error; none
of them comes with a lower bound at finite $n$. The variance of a rotated
design is a known sum of a positive-definite penalty over pairs of directions
\citep{sloan2004extremal,brauchart2014qmc}, which
connects the problem to the theory of point configurations on the sphere: the linear programming bound of
\citet{delsarte1977spherical} in the form of \citet{yudin1992minimum}, the
universal optimality theory of \citet{cohn2007universally}, and the work of
\citet{bilyk2022optimal} on the sums $\sum_{i\ne j}|u_i^\top u_j|^{\beta}$,
$\beta>0$. The expansion of our penalty that the bound requires is classical
(Section~\ref{sec:coef}).

\section{Problem setting: spherical means}
\label{sec:problem}

Every application in Section~\ref{sec:intro} requires the average of a
function $h$ over the sphere, that is, the spherical mean
\begin{equation}
\label{eq:target}
  T \;=\; \int_{\sph} h(u)\,d\sigma(u) .
\end{equation}
Throughout, $p\ge2$. We call $h$ the \emph{integrand}. We assume $h\in L^2(\sigma)$, where
$L^2(\sigma)$ is the space of functions on $\sph$ with
$\int_{\sph}h^2\,d\sigma<\infty$. The form of $h$ is fixed by the
problem. The four instances below are referred to throughout as I-1 to I-4.

\paragraph{I-1: The energy distance and its relatives.}
For a fixed $v\in\R^p$ take $h_v(u)=|u^\top v|/\kappa_p$. By Cauchy's formula
\eqref{eq:cauchy} its spherical mean is $T=\|v\|$. Now consider any
statistic of the form
\begin{equation}
\label{eq:family}
  S \;=\; \sum_a c_a\|v_a\|,
  \qquad c_a\in\R,\quad v_a\in\R^p .
\end{equation}
It is a linear combination of such means. The energy statistic
\eqref{eq:energyhat} is the case in which the $v_a$ are the pairwise
differences of sample points and $c_a\in\{2/m^2,-1/m^2\}$. Writing each norm as the
spherical mean of $h_{v_a}$ then gives \eqref{eq:projstat}. One set of directions must serve all $O(m^2)$
differences $v_a$ at once.

\paragraph{I-2: Sliced Wasserstein of order one, between a distribution and its translate.}
The sliced Wasserstein distance \eqref{eq:swdef} is a spherical mean with
integrand $h(u)=W_q^q(F^{(u)},G^{(u)})$. Suppose that $G$ is a
\emph{translate} of $F$: for some $\delta\in\R^p$, $G$ is the distribution of
$X+\delta$ when $X\sim F$. For $q=1$, then,
$W_1(F^{(u)},G^{(u)})=|u^\top\delta|$ whatever the distribution $F$ is. The
integrand therefore coincides with that of instance I-1 with $v=\delta$, up
to the factor $\kappa_p$, giving $T=\SW_1(F,G)=\kappa_p\|\delta\|$. The
translation assumption gives this closed form, here and in I-3; the
estimator itself does not need it (Section~\ref{sec:certother}).

\paragraph{I-3: Sliced Wasserstein of order two, between a distribution and its translate.}
For $q=2$, if $G$ is $F$ translated by $\delta\in\R^p$, then $W_2^2(F^{(u)},G^{(u)})=(u^\top\delta)^2$, whatever the distribution $F$ is.
Thus, the integrand is a \emph{quadratic} function of $u$, and spherical symmetry gives $T=\SW_2^2(F,G)=\|\delta\|^2/p$.
Without the translation assumption the integrand is generally no longer quadratic (I-4).

\paragraph{I-4: Sliced Wasserstein of order two, general.}
For general $F$ and $G$ the integrand $W_2^2(F^{(u)},G^{(u)})$ has no
closed form, so we study the Gaussian case, where it does. For
$F=N(\mu_1,\Sigma_1)$ and $G=N(\mu_2,\Sigma_2)$ on
$\R^p$, with means $\mu_1,\mu_2$ and covariances $\Sigma_1,\Sigma_2$, the
integrand is
\begin{equation}
\label{eq:sw2gauss}
  h(u) \;=\; (u^\top\delta)^2
       + \Bigl(\sqrt{u^\top\Sigma_1u}-\sqrt{u^\top\Sigma_2u}\Bigr)^{2},
  \qquad \delta=\mu_1-\mu_2,
\end{equation}
which is quadratic when $\Sigma_2$ is a multiple of $\Sigma_1$ but in
general is not a polynomial, and $T$ then has no closed form. This case is the reason the method is stated for arbitrary integrands.

\section{The proposed method}
\label{sec:method}

\subsection{The randomly rotated design estimator}
\label{sec:estimator}

\begin{definition}[Randomly rotated design estimator]
\label{def:estimator}
A \emph{design} is a matrix $U=[u_1\ \cdots\ u_n]\in\R^{p\times n}$ whose
columns are unit vectors, $\|u_i\|=1$, so that each column $u_i\in\sph$ is a
direction.
Let $\mathrm{O}(p)$ denote the group of $p\times p$ orthogonal matrices, and
let $Q$ be drawn independently of the data from the Haar distribution on
$\mathrm{O}(p)$, which is the uniform probability distribution on
$\mathrm{O}(p)$; we write $Q\sim\mathrm{Haar}(\mathrm{O}(p))$. The estimator is
\begin{equation}
\label{eq:est}
  \widehat T(U,Q) \;=\; \frac1n\sum_{i=1}^n h\bigl(Qu_i\bigr).
\end{equation}
\end{definition}

Throughout, $\E_Q$ and $\Var_Q$ denote expectation and variance over the
rotation $Q$ alone, with the data and the design held fixed.

\begin{theorem}[Unbiasedness and the variance identity]
\label{thm:variance}
For every design $U$ and every $h\in L^2(\sigma)$,
$\E_Q\widehat T(U,Q)=T$, and
\begin{equation}
\label{eq:genvar}
  \Var_Q\bigl(\widehat T(U,Q)\bigr)
  \;=\; \frac{n\,K(1) + \mathcal{K}_K(U)}{n^{2}} \;-\; T^{2},
  \qquad
  \mathcal{K}_K(U) \;=\; \sum_{i\ne j} K\bigl(u_i^\top u_j\bigr),
\end{equation}
where, for any two directions $u,u'\in\sph$ with inner product $r\in[-1,1]$,
\begin{equation}
\label{eq:kerneldef}
  K(r) \;=\; \E_Q\bigl[h(Qu)\,h(Qu')\bigr],
  \qquad r = u^\top u' .
\end{equation}
The right-hand side of \eqref{eq:kerneldef} depends on $u,u'$ only through $r$,
and $K$ is continuous and positive definite on $\sph$, that is,
$\sum_{i,j}c_ic_j\,K(u_i^\top u_j)\ge0$ for all directions
$u_1,\dots,u_n$ and all real $c_1,\dots,c_n$.
\end{theorem}

Theorem~\ref{thm:variance} is known: it is the worst-case-error formula for
equal-weight integration on the sphere \citep[Proposition~11]{brauchart2014qmc}
with the reproducing kernel replaced by the rotation-averaged kernel $K$ of
one integrand, and
\citet{teng2015spherical} and \citet[Proposition~4]{petrovic2026repulsive}
give special cases.

Theorem~\ref{thm:variance} reduces the placement question to one
optimization problem: minimize $\mathcal{K}_K(U)$, because nothing else in
\eqref{eq:genvar} involves $U$. We call $\mathcal{K}_K(U)$ the \emph{energy} of
the design. The name follows the literature on point configurations on the
sphere \citep{delsarte1977spherical,cohn2007universally}, where a sum of a
pairwise interaction $K$ over all pairs of points is called an energy, by
analogy with the potential energy of interacting particles. This use of the
word is unrelated to the energy distance \eqref{eq:energy}.

\subsection{The objective for distance-based statistics and sliced \texorpdfstring{$W_1$}{W1}}
\label{sec:objective}

For each distance $\|v\|$ of instance I-1, the kernel $K$ defined in
\eqref{eq:kerneldef} is explicit and depends on the data only through the
factor $\|v\|^2$; by instance I-2, the same holds, with the same kernel up to a constant
factor, for sliced $W_1$ between a distribution and its translate. Taking $h_v(u)=|u^\top v|/\kappa_p$ in Theorem~\ref{thm:variance} gives the
kernel $\|v\|^2\Phi/\kappa_p^2$ with
\begin{equation}
\label{eq:phi}
\begin{aligned}
  \Phi(r) &\;=\; \E_{w\sim\sigma}\bigl[|u^\top w|\,|u'^\top w|\bigr]
   \;=\; \frac{2}{\pi p}\Bigl(\sqrt{1-r^2}+r\arcsin r\Bigr), \\[2pt]
  \Phi'(r) &\;=\; \frac{2}{\pi p}\arcsin r ,
\end{aligned}
\end{equation}
where $u,u'\in\sph$ are any two directions with $u^\top u'=r$, the expectation
is over $w$ uniform on the sphere, and $\Phi'$ is the derivative of $\Phi$.
The closed form follows from $\E|XY|=\tfrac2\pi(\sqrt{1-r^2}+r\arcsin r)$ for
a standard bivariate normal pair $(X,Y)$ with correlation $r$, as in the
arc-cosine kernel of \citet{cho2009kernel}. The proof is given with that of
Proposition~\ref{prop:uniform} in the supplement. From \eqref{eq:phi}, $\Phi(1)=1/p$ and
$\Phi(0)=2/(\pi p)$. The estimator \eqref{eq:est} of $\|v\|$ is
the \emph{surrogate norm}
\[
  \|v\|_{QU} \;=\; \frac{1}{n\kappa_p}\sum_{i=1}^n\bigl|(Qu_i)^\top v\bigr| .
\]
For a unit vector $v$, the identity \eqref{eq:genvar} then reads
\begin{equation}
\label{eq:var}
  \Var_Q\bigl(\|v\|_{QU}\bigr)
  \;=\; \frac{\;n/p+\mathcal{K}(U)\;}{n^2\kappa_p^2} \;-\; 1,
  \qquad
  \mathcal{K}(U) := \sum_{i\ne j}\Phi\bigl(u_i^\top u_j\bigr) .
\end{equation}
Since $\Phi$ does not depend on $v$, Proposition~\ref{prop:uniform} turns
\eqref{eq:var} into a bound for every statistic of the form
\eqref{eq:family}, and the design problem for the whole family is:
\emph{minimize $\mathcal{K}(U)$ over $n$ unit vectors in $\R^p$.}

\subsection{Computing a design}
\label{sec:algorithm}

A design is computed by gradient descent on the energy, which is cheap
because the derivative $\Phi'$ in \eqref{eq:phi} gives the gradient in
closed form. Each column of $U$ must stay on the sphere, so the descent is
\emph{Riemannian}: every step projects the gradient onto the tangent space of
the sphere at each column (the directions perpendicular to it), moves along
it, and rescales each column to unit length (Algorithm~\ref{alg:energy},
$O(n^2p)$ per step). In the algorithm,
$W$ is an $n\times n$ matrix, $\nabla$ is the $p\times n$ gradient with
respect to $U$, and $\mathrm{diag}(M)$ is the diagonal matrix carrying the
diagonal of $M$.

\begin{algorithm}[htbp]
\spacingset{1}
\caption{Variance-minimizing design, by gradient descent on the energy $\mathcal{K}(U)$}
\label{alg:energy}
\begin{algorithmic}[1]
\Require dimension $p$, size $n$, restarts $R$, steps $L$, initial step size $\eta$
\For{$a=1,\dots,R$}
  \State draw $U$ with i.i.d.\ Gaussian columns, normalize
  \For{$\ell=1,\dots,L$}
    \State $W_{ij}\gets \tfrac{2}{\pi p}\arcsin(u_i^\top u_j)$ for $i\ne j$, $W_{ii}\gets 0$
    \State $\nabla \gets 2\,U W$; \quad $\nabla \gets \nabla - U\,\mathrm{diag}(U^\top\nabla)$
      \Comment{project to tangent space}
    \State $U\gets U-\eta\nabla$; normalize columns; backtrack $\eta$ if
      $\mathcal K$ increased
  \EndFor
\EndFor
\State \Return the $U$ with smallest $\mathcal{K}(U)$
\end{algorithmic}
\end{algorithm}

\paragraph{Selecting a design.}
For many pairs $(n,p)$ an optimal design is known in closed form, and
Algorithm~\ref{alg:energy} is needed only for the rest. A design with
$\sum_iu_iu_i^\top=(n/p)I_p$, where $I_p$ is the $p\times p$ identity, is
called a \emph{unit-norm tight frame}; it is an \emph{equiangular tight frame}
if, in addition, all the $|u_i^\top u_j|$, $i\ne j$, are equal. The closed
forms are: any orthonormal set when $n\le p$ (Corollary~\ref{cor:northo});
when $n=p+1$, the \emph{regular simplex frame}, with $u_i^\top u_j=-1/p$ for
$i\ne j$, constructed as $u_i=\sqrt{(p+1)/p}\,Pe_i$, where $e_1,\dots,e_{p+1}$
are the standard basis vectors of $\R^{p+1}$ and $P$ projects onto the
hyperplane orthogonal to the all-ones vector (it is the only unit-norm tight
frame of $p+1$ vectors, up to rotation and sign flips;
Section~\ref{S-sec:simplex} of the supplement); more generally, any real
equiangular tight frame, such as the six diagonals of the regular icosahedron
in $\R^3$ (Theorem~\ref{thm:etf}); and, at $p=2$, the \emph{equispaced design}
$u_i=(\cos\theta_i,\sin\theta_i)$ with $\theta_i=(i-1)\pi/n$, optimal for
every $n$ (Corollary~\ref{cor:p2}).

\subsection{Certifying a design}
\label{sec:certificate}

A lower bound on the smallest possible energy, computed by linear
programming, certifies how close any design is to optimal. The bound is needed
because Algorithm~\ref{alg:energy} is a local method for a nonconvex problem,
so a small $\mathcal{K}(U)$ could still be far from the minimum. The
certificate is the linear programming bound of \citet{delsarte1977spherical},
in the energy form of \citet{yudin1992minimum}; \citet{bilyk2022optimal}
apply the same bound to frame energies.
Throughout, $P_k^{(p)}(t)$ denotes the Gegenbauer polynomial
of degree $k$ associated with $\sph$, where $t\in[-1,1]$
represents the inner product of two unit vectors.
These polynomials are orthogonal on $[-1,1]$ with respect
to the weight $(1-t^2)^{(p-3)/2}$, which, up to a
normalizing constant, is the density of $u^\top v$
for independently and  uniformly distributed directions
$u,v\in\sph$; they are normalized so that $P^{(p)}_k(1)=1$. Every continuous function $g$ on $[-1,1]$ has an expansion
$g=\sum_{k\ge0}g_kP^{(p)}_k$, and by Schoenberg's
theorem \citep{schoenberg1942positive} $g$ is positive definite on $\sph$,
in the sense of Theorem~\ref{thm:variance}, exactly when every $g_k\ge0$. We write $\widehat\Phi_k$
for the coefficients of $\Phi$ itself. They are computed in closed form in
Section~\ref{sec:coef}; the first is $\widehat\Phi_0=\kappa_p^2$. The design's \emph{moments} are
\[
  M_k(U) \;:=\; \sum_{i,j=1}^{n}P^{(p)}_k\bigl(u_i^\top u_j\bigr)\;\ge\;0 .
\]
They are nonnegative because $P^{(p)}_k$ is itself positive definite.

\begin{theorem}[Delsarte--Yudin bound; \citealp{delsarte1977spherical,yudin1992minimum}]
\label{thm:dy}
Let $F:[-1,1]\to\R$ be continuous, and define
\[
  \mathcal K_F(U)
  :=\sum_{i\ne j}F(u_i^\top u_j).
\]
Let $g:[-1,1]\to\R$ be continuous with Gegenbauer
expansion $g=\sum_k g_kP_k^{(p)}$ satisfying
\begin{equation}
\label{eq:dyconds}
  \text{(C1) } g(t)\le F(t)\ \ \forall t\in[-1,1],
  \qquad
  \text{(C2) } g_k\ge0\ \ \forall k\ge1 .
\end{equation}
Then every design $U=[u_1\ \cdots\ u_n]$ of unit
vectors in $\R^p$ obeys
\begin{equation}
\label{eq:dy}
  \mathcal K_F(U)\ge n^2g_0-n\,g(1).
\end{equation}
Equality holds if and only if
\emph{(i)} $g(u_i^\top u_j)=F(u_i^\top u_j)$
for all $i\ne j$, and
\emph{(ii)} $g_kM_k(U)=0$ for every $k\ge1$.
\end{theorem}

Applied to $F=\Phi$, for which $\mathcal K_\Phi(U)=\mathcal K(U)$, the
theorem bounds the variance of every design from below: by
\eqref{eq:var},
\[
  \Var_Q\bigl(\|v\|_{QU}\bigr)
  \ge
  \|v\|^2
  \left[
  \frac{n/p+n^2g_0-n\,g(1)}
       {n^2\kappa_p^2}-1
  \right].
\]

Two numbers summarize how a design $U$ compares with a bound $B\le\min_U\mathcal{K}(U)$.
The \emph{relative energy gap} is $1-B/\mathcal{K}(U)$. The \emph{certified
variance ratio} is $\Var_Q/\Var_Q^{\mathrm{LB}}$, the variance of the design
divided by the smallest variance that the bound allows, obtained by
substituting $B$ for $\mathcal{K}(U)$ in \eqref{eq:var}. A ratio of one proves
that $U$ is a global minimizer; a ratio of $1.1$ proves that the variance of
$U$ is at most $1.1$ times the smallest variance any design of the same size
can achieve. We say that the certificate \emph{closes} on $U$ when $B$ equals
$\mathcal{K}(U)$, so that the ratio is one.

We call a function $g$ \emph{admissible} when it satisfies (C1) and (C2).
Finding the best certificate is a linear program: maximizing $n^2g_0-ng(1)$
over the coefficients $g_k$ of an admissible $g$.
This linear program is the dual of a relaxed design problem, in which the design is replaced
by the distribution of its pairwise inner products and only the constraints
$M_k\ge0$ are kept. The bound \eqref{eq:dy} is weak duality for this pair of
linear programs, and (i)--(ii) are the complementary slackness conditions.
Replacing an admissible $g$ by its even part
$\tfrac12\bigl(g(t)+g(-t)\bigr)$ never weakens the bound (Section~\ref{S-sec:evencert} of
the supplement).

The choice $g=\Phi$ is admissible but returns only the trivial bound $\Var_Q\ge0$.
A stronger bound needs an even admissible $g$ that is lower than $\Phi$ near
$t=\pm1$ while keeping its average $g_0$ close to $\widehat\Phi_0$.
We use three constructions, and the certified variance ratio
attached to a design is the best of them. The first, a tangent to $\Phi$,
gives the closed-form bound of Section~\ref{sec:closedform}.

The second, a Hermite interpolant of $\Phi$ at the inner products of the
design, satisfies (C1) automatically and proves a design optimal when its
inner products take few values (Section~\ref{S-sec:hermite} of the
supplement); Theorem~\ref{thm:etf} is its simplest case.

\emph{The third, the linear programming approach, applies to every $(n,p)$ and yields a
rigorous lower bound once small violations of the constraints are
corrected.}
We optimize over even polynomials $g$ of degree at most $2D$, enforce (C1)
on a finite grid with a margin that bounds how far it can fail between grid
points and an allowance for floating-point error, and then repair any remaining violation at a known cost to the bound,
so that the result is a rigorous lower bound (Section~\ref{S-sec:lprepair}
of the supplement). This route supplies the certificate of every library
entry that has no closed form; the bound improves little beyond $D=8$.

\subsection{The library}
\label{sec:library}

A design is computed once and reused indefinitely, so the natural product of
the method is a table rather than an algorithm. We build the table over the grid
$n/p\in\{1,1.5,2,3,4\}$ for thirteen values of $p$ between $2$ and $50$. We
add the closed-form cases $n=p$ and $n=p+1$ and the powers of two at small
$p$, for $99$ entries in all. Each entry is the best of the closed-form
constructions of Section~\ref{sec:algorithm} and Algorithm~\ref{alg:energy},
and each is certified as in Section~\ref{sec:certificate}. Public tables of
spherical $t$-designs (point sets over which every polynomial of degree at
most $t$ averages exactly to its spherical mean) exist for $\mathbb{S}^2$ and $\mathbb{S}^3$
\citep{womersley2018efficient}. The library differs from them
in three ways: it covers $p\le50$, it optimizes the variance rather
than the largest exact degree $t$, and it attaches a certificate to every entry.

Thirty-five entries are optimal up to rounding: each is a floating-point
copy of an equiangular tight frame or equispaced design, proved optimal by
Theorem~\ref{thm:etf} or Corollary~\ref{cor:p2}, and meets the certificate
to rounding error. They are twelve orthonormal sets at $n=p$, ten simplex
frames at $n=p+1$, five equispaced designs at $p=2$, and eight designs found
by the local method, two of which, at $(16,6)$ and $(11,10)$, are tight only
to about $10^{-9}$. For the other 64 entries the certificate is the only
guarantee. All optimality is among equal-weight designs under one common
rotation. The certified
variance ratio has median $1.009$ and never exceeds $1.16$. The relative
energy gap has median $1.0\times10^{-5}$ and maximum $2.8\times10^{-4}$;
whether these small gaps lie in the designs or in the bound is open
(Section~\ref{S-sec:certlimits} of the supplement). The library also inverts \eqref{eq:var} to choose
the smallest $n$ that meets a tolerance on the relative standard deviation
(Table~\ref{S-tab:budget} of the supplement): $0.05$ at $p=10$ takes $n=20$
library directions against $198$ i.i.d.\ ones. Section~\ref{S-sec:libentry}
of the supplement lists what each entry records.

\section{Theoretical results, and what they mean in practice}
\label{sec:theory}

\subsection{The kernel inherits the integrand's harmonics}
\label{sec:harmonics}

The variance of the estimator splits into a sum over degrees, and each term
is a property of the integrand times a property of the design. The splitting
uses spherical harmonics, the analogue on the sphere of the Fourier basis on
a circle. A \emph{spherical harmonic of degree $k$} is the restriction to $\sph$
of a homogeneous polynomial of degree $k$ in $p$ variables whose Laplacian is
zero; these functions form a finite-dimensional space $\mathcal{H}_k$, the
spaces for different $k$ are orthogonal in $L^2(\sigma)$, and every
$h\in L^2(\sigma)$ is the sum of its components in them
\citep{muller1966spherical}. The Gegenbauer coefficients of the kernel $K$ in
Theorem~\ref{thm:variance} are exactly the squared $L^2$ norms of these
components of the integrand. This form of the variance is known
\citep[Section~3.1]{clement2026fast}; see also
\citet[Lemma~9]{brauchart2014qmc}.

\begin{theorem}[Harmonic transfer]
\label{thm:transfer}
Let $h=\sum_{k\ge0}h_k$ be the decomposition of $h$ into spherical harmonics,
$h_k\in\mathcal{H}_k$.
Then
\begin{equation}
\label{eq:transfer}
  K \;=\; \sum_{k\ge0}\ \|h_k\|_{L^2(\sigma)}^{2}\ P^{(p)}_k ,
  \qquad\text{in particular}\qquad
  \widehat K_0=T^2
  \quad\text{and}\quad
  K(1)=\|h\|_{L^2(\sigma)}^2 ,
\end{equation}
where $\widehat K_k$ denotes the $k$th Gegenbauer coefficient of $K$.
Consequently
\begin{equation}
\label{eq:varharm}
  \Var_Q\bigl(\widehat T\bigr)
  \;=\; \frac{1}{n^{2}}\sum_{k\ge1}\ \frac{\|h_k\|^{2}}{d_k}\,
        \Bigl\|\sum_{i=1}^{n}\mathbf{Y}_k(u_i)\Bigr\|^{2}
  \;=\; \frac{1}{n^{2}}\sum_{k\ge1}\ \|h_k\|^{2}\,M_k(U),
\end{equation}
where $d_k=\dim\mathcal{H}_k$, $\mathbf{Y}_k(u)$ collects an orthonormal basis
of $\mathcal{H}_k$ evaluated at $u$, and $M_k(U)$ is the moment defined in
Section~\ref{sec:certificate}. Every term is nonnegative.
\end{theorem}

\begin{corollary}[Exactness and reusability; \citealp{monahan1997spherical,teng2015spherical}]
\label{cor:exact}
Suppose $\{\pm u_1,\dots,\pm u_n\}$ is a spherical $t$-design, i.e.\ $M_k(U)=0$
for every even $k$ with $2\le k\le t$. Then $\Var_Q(\widehat T)=0$ for
\emph{every} even integrand $h$ (that is, $h(-u)=h(u)$, as holds for every
integrand in this paper) that is a polynomial of degree at most $t$. More
generally, whenever $M_k(U)=0$ the degree-$k$ term of \eqref{eq:varharm}
vanishes for every integrand at once.
\end{corollary}

Theorem~\ref{thm:transfer} also explains when \emph{orthogonal coupling}, the
use of a randomly rotated orthonormal basis as the $n=p$ directions, lowers
the variance and when it raises it, as \citet{rowland2019orthogonal} found
that it can (Section~\ref{S-sec:orthcoupling} of the supplement).

\begin{proposition}[Monte Carlo baseline]
\label{prop:mc}
For $u_1,\dots,u_n$ i.i.d.\ uniform on $\sph$,
$\E\,\mathcal{K}_K(U)=n(n-1)T^2$. The variance \eqref{eq:genvar} therefore averages to
$\E\Var_Q=\bigl(K(1)-T^2\bigr)/n=\Var_\sigma(h)/n$, the exact variance of the ordinary Monte Carlo estimator,
where $\Var_\sigma(h)=\int_{\sph}h^2\,d\sigma-T^2$ is the variance of $h(u)$
for $u\sim\sigma$.
A design improves on this baseline variance when $\mathcal{K}_K(U)<n(n-1)T^2$.
\end{proposition}

\subsection{One design serves every direction, hence every statistic}
\label{sec:uniform}

\begin{proposition}[One design serves every direction, hence every statistic]
\label{prop:uniform}
The kernel $\Phi$ does not depend on $v$. Hence \eqref{eq:var} is the same number for every unit $v$ and scales as $\|v\|^2$ otherwise. A design minimizing $\mathcal{K}$ therefore minimizes the variance of the surrogate norm \emph{simultaneously in all directions}.
Consequently, for any statistic $S$ of the form \eqref{eq:family}, the
projected statistic $\widehat S=\sum_ac_a\|v_a\|_{QU}$ is unbiased for $S$, and
\[
  \Var_Q\bigl(\widehat S\bigr)
  \;\le\; \Bigl(\sum_a|c_a|\,\|v_a\|\Bigr)^{2}\ \Var_Q\bigl(\|v\|_{QU}\bigr)
\]
for every unit vector \(v\), so minimizing $\mathcal K(U)$ provides a uniform bound on the normalized variance across data sets.
\end{proposition}

\begin{proposition}[Tight-frame condition]
\label{prop:tightframe}
$M_2(U)=0$ if and only if
\begin{equation}
\label{eq:tf}
  \sum_{i=1}^n u_iu_i^\top \;=\; \frac np\, I_p,
\end{equation}
i.e.\ if and only if $\{u_i\}$ is a unit-norm tight frame. Equivalently,
$\{\pm u_i\}$ is a spherical $3$-design. For the kernel $\Phi$ the degree-two Gegenbauer
coefficient is $\widehat\Phi_2=d_2\kappa_p^2/(p+1)^2>0$
(Lemma~\ref{S-lem:coef} of the supplement). Take the integrand $h_v$ of I-1, whose estimator is
the surrogate norm $\|v\|_{QU}$ of Section~\ref{sec:objective}. Its kernel is
$K=\|v\|^2\Phi/\kappa_p^2$, so the degree-two term of \eqref{eq:varharm} is
$\|v\|^2\widehat\Phi_2M_2(U)/(n\kappa_p)^2$. For any nonzero $v$, this term is strictly positive
unless $U$ is a unit-norm tight frame, in which case
it vanishes.
\end{proposition}

Proposition~\ref{prop:tightframe} motivates tight-frame designs (orthonormal
bases, regular simplices, equiangular tight frames), but removing the
degree-two term does not by itself minimize the variance, which also depends
on the higher degrees: a minimizer of $\mathcal K$ may trade a small $M_2$
penalty for a larger $M_4$ saving
(Section~\ref{S-sec:tightframedetails} of the supplement).

\subsection{The Gegenbauer coefficients of \texorpdfstring{$\Phi$}{Phi}}
\label{sec:coef}

The expansion of $\Phi$ that the certificate needs is classical: its
coefficients are the squared Funk--Hecke multipliers of $|t|$, times the
dimensions of the harmonic spaces, and these multipliers are known in closed
form \citep[Appendix~D.2]{bourgain1988projection,bach2017breaking}.
Two of its properties drive the results that follow. First, the
Gegenbauer coefficients $\widehat\Phi_k$ vanish for odd $k$, are
nonnegative, and decay like $k^{-4}$ in \emph{every} dimension
(Lemma~\ref{S-lem:coef} of the supplement). At $p=2$ the decay gives the
variance of the equispaced design (Section~\ref{S-sec:p2check} of the
supplement) as
\[
  \Var_Q=\tfrac{\zeta(4)}{8}\,n^{-4}+O(n^{-6}),
\]
with $\zeta$ the Riemann zeta function. Second, as a function of $\tau=2r^2-1$, $\Phi$ is
\emph{absolutely monotone} on $[-1,1]$: it and all its derivatives are
nonnegative there (Lemma~\ref{S-lem:cm} of the supplement). This makes the
interpolation error of the Hermite certificate nonnegative, and it brings in the universal
optimality theory of \citet{cohn2007universally} for configurations of lines
(Section~\ref{sec:closedform}).

\subsection{Closed-form certificates: equiangular tight frames and orthonormal sets}
\label{sec:closedform}

Choosing $g$ as a tangent line to $\Phi$, viewed as a function of $\tau$,
gives a certificate in closed form, tight exactly on the equiangular tight
frames and analogous to the bound of \citet{welch1974lower} on the coherence
$\max_{i\ne j}|u_i^\top u_j|$ of $n$ unit vectors. The optimality
of equiangular tight frames is known: as sets of lines they are sharp
configurations (an $s$-distance set that is a spherical $(2s-1)$-design),
which minimize every energy absolutely monotone in $\tau$
\citep[Theorem~8.2]{cohn2007universally}.

\begin{theorem}[Closed form]
\label{thm:etf}
Let $n\ge p$ and set $\alpha_W=\sqrt{(n-p)/\bigl(p(n-1)\bigr)}$. Every design of
$n$ unit vectors in $\R^p$ satisfies
\begin{equation}
\label{eq:etfbound}
  \mathcal{K}(U)\;\ge\;n(n-1)\,\Phi(\alpha_W),
\end{equation}
with equality if and only if $\{u_i\}$ is an equiangular tight frame, that
is, a unit-norm tight frame with $|u_i^\top u_j|=\alpha_W$ for all $i\ne j$.
In that case $U$ is a global minimizer of $\mathcal{K}$ and
$\Var_Q=\bigl[n/p+n(n-1)\Phi(\alpha_W)\bigr]/(n^2\kappa_p^2)-1$.
\end{theorem}

The bound certifies, with no computation, every real equiangular tight frame
\citep[tabulated by][]{fickus2016table}, including the orthonormal bases at
$n=p$ and the simplex frames at $n=p+1$.

\begin{corollary}[Fewer directions than dimensions]
\label{cor:northo}
For every $n\le p$,
\[
  \min_U \mathcal{K}(U) \;=\; n(n-1)\,\Phi(0) \;=\; \frac{2n(n-1)}{\pi p},
  \qquad
  \min_U\Var_Q \;=\; \frac{n/p+2n(n-1)/(\pi p)}{n^2\kappa_p^2}-1,
\]
both attained exactly by the orthonormal sets.
\end{corollary}

The corollary holds because $\Phi$ increases in $|r|$. The orthonormal set at $n\le p$ is the randomly rotated
basis recommended in the sliced Wasserstein literature; for the kernel $\Phi$
it is optimal.

\begin{corollary}[Equispaced lines in the plane]
\label{cor:p2}
For $p=2$ and every $n$, the equispaced design $u_i=(\cos\theta_i,\sin\theta_i)$,
$\theta_i=(i-1)\pi/n$, minimizes $\mathcal K(U)$.
\end{corollary}

The corollary follows from \citet{cohn2007universally}: doubling angles maps
the lines to points $z_i$ of the circle with $z_i^\top z_j=\tau$ and the
equispaced design to the regular $n$-gon, which is sharp
\citep[Table~1]{cohn2007universally} and so minimizes every energy that is
absolutely monotone in $\tau$ \citep[Theorem~1.2]{cohn2007universally}.

\subsection{The sliced Wasserstein distances and other integrands}
\label{sec:certother}

\emph{The certificate transfers to any integrand; how much it says depends on
whether the kernel is known.} Theorem~\ref{thm:dy} uses nothing specific to
$\Phi$: it holds with $\Phi$ replaced by the kernel $K$ of any integrand, so
only the input to the theorem changes, the Gegenbauer coefficients of $K$, which we compute
by Gauss--Jacobi quadrature when no closed form exists. When one distribution
is a translate of the other (I-2 and I-3), $K$ is explicit and does not depend on the
data, and the results below are exact. In general (I-4), $K$ depends on the
two distributions, which in practice are unknown, so it can only be
estimated; the estimator remains unbiased with the variance of
Theorem~\ref{thm:variance}, but no design is proved optimal, and
Section~\ref{sec:sliced} finds large gains but an uninformative certificate.
The integrand enters only through the coefficients $\widehat K_k$, so which
design is optimal depends on the integrand, but the machinery that certifies
it does not.

For a kernel that is a polynomial in $r$ the certificate is immediate. The
choice $g=K$ is admissible and gives the bound $\Var_Q\ge0$, which is
attained exactly by the designs with $M_k(U)=0$ for every $k\ge1$ with
$\widehat K_k>0$ (Proposition~\ref{S-prop:polycert} of the supplement); no
grid, margin or repair is needed. For any other kernel infinitely many
$\widehat K_k$ are positive, and the same choice gives a bound that is
typically not attained.

\emph{Sliced $W_1$ between a distribution and its translate, instance I-2,
is the same design problem as the energy distance.} Its kernel is $\|\delta\|^2\Phi$, a constant
multiple of $\Phi$, so every design certified for the energy distance is
certified for sliced $W_1$ with the same certified variance ratio.

\emph{Sliced $W_2$ between a distribution and its translate, instance I-3,
is estimated exactly by any unit-norm tight frame, and so already by one orthonormal basis.} Its
integrand $(u^\top\delta)^2$ is quadratic, so its kernel is a polynomial
with harmonic content only in degrees $0$ and $2$. For $\delta\ne0$ the
designs with $\Var_Q=0$ are therefore exactly the unit-norm tight frames,
which exist for every $n\ge p$ \citep{benedetto2003finite}, and the certificate closes at every
$n\ge p$ (Section~\ref{S-sec:sw2translation} of the supplement). Random
directions, by contrast, have relative root mean squared error
$\sqrt{2(p-1)/((p+2)n)}$.
More directions add nothing for sliced $W_2$ alone; when the same
projections also serve a statistic that benefits from them, such as the
energy distance, the design should remain a unit-norm tight frame, for
example a union of $n/p$ independently rotated orthonormal bases, so that
sliced $W_2$ stays exact. For the kernel $\Phi$, by contrast, a minimizer
need not be a tight frame (Section~\ref{sec:uniform}).

\subsection{The gain does not disappear in high dimension}
\label{sec:ratio}

The gain of an optimized design over i.i.d.\ directions depends mainly on
the ratio $n/p$, not on the dimension itself. Let $\Var_{\mathrm{iid}}=\Var_\sigma(h_v)/n$ be the i.i.d.\ variance of
Proposition~\ref{prop:mc}.
At fixed $n/p$, the variance ratio $\Var_{\mathrm{iid}}/\Var_Q$ is nearly constant across $p$.
At $n=p$, it is $8.81$, $8.43$, $8.21$, $8.13$ and $8.10$ for $p=10$, $20$, $50$, $100$ and $200$, respectively.
At
$n=2p$, it ranges from $10.40$ to $8.14$ over the same dimensions.
At $n=p/2$, where the design can do no better than an orthonormal set, it is below $1.8$ (Table~\ref{S-tab:ratio} of the supplement).
As $p\to\infty$ at $n=p$, the ratio decreases to
$(\pi-2)/(\pi-3)\approx8.06$, with $\Var_Q=(\pi-3)/(2p)+O(p^{-2})$
(Proposition~\ref{S-prop:efflimit} of the supplement).

In practice, then, $n$ should be at least $p$, from which point the gain is
about eightfold or better in every dimension we computed. The much larger
gains at small $p$, such as $4.5\times10^5$ at $p=2$, $n=64$
(Section~\ref{sec:numvar}), should not be expected in higher dimensions
(Section~\ref{S-sec:slopesdetails} of the supplement).

\subsection{A design affects the power of a test, never its validity}
\label{sec:validity}

A permutation test of $H_0:F=G$ based on the projected statistic keeps
its nominal level $\alpha$, whatever the design.

\begin{proposition}[Validity is unaffected by the design]
\label{prop:validity}
Fix any design $U$ chosen independently of the data,
and draw $Q$ independently of the data. Under $H_0$,
the pooled sample is exchangeable. Conditional on
$U$, $Q$, and the pooled observations, the permutation
distribution of the projected statistic is therefore
its exact conditional null distribution. Hence the
permutation test has level at most $\alpha$. The level is exactly
$\alpha$ when ties have probability zero and $\alpha$ times the number of
permutations, the observed one included, is an integer.
\end{proposition}

This is the standard argument for permutation tests \citep{hemerik2018exact},
applied conditionally on $(U,Q)$. Because the level is fixed, two designs can
differ only in power.

\section{Computational study}
\label{sec:apps}

Models, parameters and supporting tables are in Section~\ref{S-sec:details}
of the supplement.

\subsection{Variance against random directions}
\label{sec:numvar}

Across every dimension computed, a certified design has a much smaller variance
than the same number of random directions. This study measures that gain,
from the exact formula \eqref{eq:var}, over $2\le p\le50$ and $n\le64$
(Figure~\ref{S-fig:variance} of the supplement, whose caption lists every
ratio quoted here). At $n=64$ the variance is
$4.5\times10^5$ times smaller in the plane (i.e., $p=2$) and $1.2\times10^3$ times smaller
at $p=3$.
It is $30$, $15$, $9.8$ and $8.3$ times smaller at $p=8$, $12$,
$20$ and $50$, respectively. At $p=2$ the gain
grows without bound in $n$, consistent with the $n^{-4}$ against $n^{-1}$
rates of Section~\ref{sec:coef} and Proposition~\ref{prop:mc}. In higher dimensions the gain at fixed $n$
is large but grows only slowly with $n$. Fitted slopes of $\log\Var_Q$
against $\log n$ at $p=2$ and $20$ agree with $-(p+2)/(p-1)$, twice the
worst-case exponent of \citet{bourgain1989approximation,bourgain1993approximating},
but rest on few points, and no proof is known (Table~\ref{S-tab:slopes} of
the supplement).

\subsection{Two-sample testing}
\label{sec:power}

In a two-sample energy test, designed directions give higher power than
the same number of random directions at every budget tried, and random
directions need about three times as many directions to match them. The
purpose of this study is to see how the variance gain of
Section~\ref{sec:numvar} translates into power, in a controlled setting
where the exact $O(m^2)$ test is the benchmark. The test compares $m=250$ observations per group in $p=20$
dimensions, against an alternative with the same mean and covariance as the
null (a scale mixture of Gaussians), which differs from it only in moments
of order four and higher; an \emph{omnibus} test, one consistent against
every alternative, such as the energy test, detects it.
The model, its calibration and the full results are in
Section~\ref{S-sec:powerdetails}, Table~\ref{S-tab:power} and
Figure~\ref{S-fig:power} of the supplement.

Three findings stand out ($500$ replications; standard error at most
$0.022$). First, at $n=p=20$ the design reaches power $0.670$
against $0.486$ for the same number of random directions, while the exact
test reaches $0.794$; random directions need $n\approx67$ to match the
design, a ratio of $3.3$. Second, the design's power rises to $0.744$ at
$n=40$ and then levels off, while random directions keep climbing toward it;
Section~\ref{sec:decomp} explains both this plateau and why the ratio $3.3$
is smaller than the variance ratio of $8.43$ for the surrogate norm. Third,
the rejection rate under $H_0$ (the \emph{size}) is within Monte Carlo error
of the nominal $0.05$ for every $n$ but one, as
Proposition~\ref{prop:validity} requires; the exception is discussed in
Section~\ref{S-sec:powerdetails} of the supplement.

\subsection{Validating a simulation model}
\label{sec:validation}

In a realistic simulation-validation problem, ten certified directions
recover most of the power of the exact test, match about forty random
directions, and make the test $32$ times faster than the exact one at $4000$
shifts per group. The study of Section~\ref{sec:power} uses Gaussian data and a
moderate sample; the purpose of this one is to ask whether the gain survives in a realistic
application, where the data are skewed, dependent across coordinates and have
no parametric form, and what it buys in computing time as the sample grows.
The application is the validation of a simulation model: deciding whether a
candidate model reproduces the output of the system it represents. The
system is a ten-station tandem queue (ten service stations in series), the
candidate model gets the first station's service rate wrong by a factor
$1+\varepsilon$, and each observation is the vector of peak sojourn times
(time from arrival to departure) at the ten stations during one independent
shift, so $p=10$. The energy permutation test compares $m=200$ shifts from
each. The model, its parameters, the reason for independent shifts rather
than one long run, and the timing study are in
Section~\ref{S-sec:queuedetails} of the supplement.

Three findings, from Table~\ref{S-tab:validation} of the supplement and the
timing study, support that summary.
\begin{enumerate}
\item \emph{Ten certified directions recover most of the power of the exact
test.} At $\varepsilon=0.09$ the design reaches $0.717$ against $0.743$ for
the exact test, while ten random directions reach $0.613$.
\item \emph{Random directions need two to four times as many directions to
match the design.} The design column agrees with the i.i.d.\ columns at
$n=40$ and $n=80$ to within about one standard error at every $\varepsilon$,
while at $n=20$ the i.i.d.\ test is clearly weaker ($0.613$ against $0.717$ at
$\varepsilon=0.09$).
\item \emph{The saving in time grows with the sample size and is decisive for
large samples.} One complete test, $199$ permutations included, with ten
design directions is $1.3$, $5.6$ and $32.5$ times faster than the exact test
at $m=200$, $1000$ and $4000$ shifts per group
(Table~\ref{S-tab:validationcost} of the supplement). At $m=4000$, a hundred
candidate models cost two minutes rather than an hour. Below a few hundred
observations per group the two costs are comparable, and the exact statistic
is the sensible choice.
\end{enumerate}
Every method holds its nominal level, as Proposition~\ref{prop:validity}
requires.

\subsection{What a design can and cannot affect}
\label{sec:decomp}

How many random directions a certified one is worth depends on how much of the
statistic's variability comes from the directions rather than from the
data. The purpose of this study is to measure that share. Consider the variance of the projected statistic over both the data and the
rotation. By the law of total variance, it splits as
\begin{equation}
\label{eq:decomp}
  \Var(\widehat S) \;=\; \underbrace{\Var\bigl(\E[\widehat S\mid \text{data}]\bigr)}_{\text{sampling}}
   \;+\; \underbrace{\E\bigl[\Var(\widehat S\mid \text{data})\bigr]}_{\text{design}} .
\end{equation}
Only the second term depends on $U$; we call its fraction of the total the
\emph{design share}, the part of the variance that a better design is in a
position to remove. Both terms can be simulated directly:
fix the data and vary the rotation for the second, and vary the data for the
first. Table~\ref{S-tab:decomp} of the supplement reports the result.

\emph{The design share limits what a variance ratio can do for the
statistic.} A design can only remove the variance it accounts for: $13\%$
in the testing study at $n=40$, and under $5\%$ in the validation study
(Table~\ref{S-tab:decomp} of the supplement). With share $s$, dividing the
design's part by $r$ multiplies the total variance by $1-s+s/r$. This is
consistent with the power in Section~\ref{sec:power} leveling off from
$n=40$ (Figure~\ref{S-fig:power} of the supplement), though power depends
on more than the variance.
A user should therefore estimate the design share, by the simulation just described, before choosing $n$.

\emph{The statistic's variance ratio is not the norm's, and can fall on
either side of it.} The reason is that Proposition~\ref{prop:uniform}
controls the surrogate norm through a bound, not an identity. A
distance-based statistic is a \emph{signed} combination $\sum_ac_a\|v_a\|$,
and which degrees of its spherical-harmonic decomposition carry the signal
is a property of the alternative, not of the design. The realized ratio is the one that governs; at $n=p$ in the
testing study it is $3.6$, close to the ratio of $3.3$ in the number of
directions found from power alone in Section~\ref{sec:power}.

\subsection{A real data set: pulsar candidates}
\label{sec:realdata}

On real survey data, the certified designs estimate the distance between two
populations with a quarter of the error of random directions and beat
orthogonal coupling; in a test their gain is small. The HTRU2 data
\citep{lyon2016fifty} hold $17{,}898$ candidate pulsar signals from a radio
survey, each summarized by eight skewed and heavy-tailed features and
labeled by human annotators as noise or interference ($16{,}259$) or as a
pulsar ($1{,}639$). Each feature is standardized, so $p=8$. Details are in
Section~\ref{S-sec:realdatadetails} of the supplement.

\emph{Estimating the distance between the two populations.} On the full
data, the energy distance between noise and pulsar candidates takes about
$5$\,s to compute exactly and $0.016$\,s from eight design directions. With
the data held fixed, the relative standard deviation over rotations is
$8.3\%$ for the design against $32\%$ for eight random directions
(Table~\ref{tab:realdata}, right). At $n=8$ the design is the randomly
rotated orthonormal basis already used for sliced Wasserstein distances. At
$n=16$ and $32$ the library designs are new, and they also beat orthogonal
coupling, a union of $n/p$ independently rotated orthonormal bases
\citep{rowland2019orthogonal}: $5.1\%$ and $2.6\%$, against $6.0\%$ and
$4.1\%$, and $20\%$ and $16\%$ for random directions. For the squared sliced
$W_2$ distance, for which no design is guaranteed optimal, the variance is
$370$ to $1100$ times smaller than with random directions and $1.3$ to $3.6$
times smaller than with orthogonal coupling.

\emph{Detecting contamination.} A clean sample of $m=200$ noise candidates is
compared with a sample of $200$ in which a fraction $\eta$ are pulsars, both
drawn without replacement, so that at $\eta=0$ the permutation null holds
exactly. At $\eta=0.10$ and $0.15$, eight design directions reject with
probability $0.748$ and $0.978$, as thirty-two random directions do ($0.744$
and $0.980$), against $0.714$ and $0.960$ for eight
(Table~\ref{tab:realdata}, left). The margin is under two standard errors,
for the reason given in Section~\ref{sec:decomp}: at $\eta=0.15$ random
directions account for $39\%$ of the variance of the statistic and the design
for $5\%$; the rest comes from the data.

\begin{table}[htbp]
\centering\spacingset{1}
\small
\caption{The HTRU2 pulsar data. Left: probability of rejecting when a
fraction $\eta$ of the second sample are pulsars ($m=200$ per sample, $199$
permutations, level $0.05$, $500$ replications, standard error at most
$0.022$); the $\eta=0$ row is the size. Right: relative standard deviation,
in percent, over $400$ rotations with the full data held fixed, of the
energy distance and the squared sliced $W_2$ distance between noise and
pulsar candidates, for the design (des.), orthogonal coupling (coup.) and
i.i.d.\ directions; at $n=p=8$ coupling is the design.}
\label{tab:realdata}
\setlength{\tabcolsep}{3pt}
\begin{tabular}{lrrrrr}
\toprule
& & design & \multicolumn{3}{c}{i.i.d.} \\
\cmidrule(lr){4-6}
$\eta$ & exact & $8$ & $8$ & $16$ & $32$ \\
\midrule
$0.00$ & $0.040$ & $0.052$ & $0.058$ & $0.054$ & $0.048$ \\
$0.05$ & $0.232$ & $0.216$ & $0.232$ & $0.224$ & $0.234$ \\
$0.10$ & $0.804$ & $0.748$ & $0.714$ & $0.724$ & $0.744$ \\
$0.15$ & $0.990$ & $0.978$ & $0.960$ & $0.966$ & $0.980$ \\
$0.20$ & $1.000$ & $1.000$ & $0.992$ & $1.000$ & $1.000$ \\
\bottomrule
\end{tabular}
\hspace{1em}
\begin{tabular}{rrrrrrr}
\toprule
& \multicolumn{3}{c}{energy} & \multicolumn{3}{c}{sliced $W_2^2$} \\
\cmidrule(lr){2-4}\cmidrule(lr){5-7}
$n$ & des. & coup. & i.i.d. & des. & coup. & i.i.d. \\
\midrule
$8$  & $8.3$ & ---   & $32.3$ & $2.2$ & ---   & $41.6$ \\
$16$ & $5.1$ & $6.0$ & $20.3$ & $1.3$ & $1.5$ & $28.5$ \\
$32$ & $2.6$ & $4.1$ & $15.8$ & $0.6$ & $1.1$ & $20.3$ \\
\bottomrule
\end{tabular}
\end{table}

\subsection{Sliced Wasserstein distances}
\label{sec:sliced}

The library designs, used unchanged, serve sliced Wasserstein estimation,
whose integrand they were not optimized for. Between a distribution and its
translate, simulation confirms the predictions of Section~\ref{sec:certother}
(Section~\ref{S-sec:sliceddetails} of the supplement); this study measures
the gain between general distributions.

\emph{Sliced $W_2$ between Gaussians with unequal covariances shows large
gains, and the current limit of the certificate.} Here the integrand
\eqref{eq:sw2gauss} is not polynomial, and its kernel has no closed form, so
it is simulated, expanded and certified numerically, which needs both
Gaussians known; the gains are an empirical finding, not a guarantee: between $55$ and $2000$ (Table~\ref{S-tab:slicedgen} of the
supplement).
Theorem~\ref{thm:transfer} says why: here degrees above two carry only
$0.08\%$, $1.4\%$ and $0.9\%$ of the integrand's variance at $p=5$, $10$
and $20$, so a design with $M_2$ near zero is nearly exact. This is
measured on these instances; for other covariance pairs degree four can
dominate (Section~\ref{S-sec:sliceddetails} of the supplement). The certificate,
computed against a heuristic lower envelope of the estimated kernel
(Section~\ref{S-sec:sliceddetails} of the supplement), states only
$\Var_Q\ge0$, which holds regardless: the achieved variance is of order $10^{-6}$, while
the kernel is estimated to relative accuracy of about $10^{-3}$.

\section{Conclusion}
\label{sec:conc}

This paper makes the choice of projection directions a certified optimization
problem. For every mean over directions, the randomly rotated estimator is
unbiased and its variance is an exact pairwise energy. For each distance
from which the energy distance and related statistics are built, and for
sliced Wasserstein distances between a distribution and its translate, that
energy does not depend on the data, so designs are computed once and
certified by a linear programming bound; for the full statistic they
minimize a bound on its variance. For general
sliced Wasserstein distances, a guarantee that does not require knowing the
distributions remains open.

\section*{Disclosure Statement}
The authors report there are no competing interests to declare.

\section*{Declaration of Generative AI Use}
The authors used AI tools to help draft
and edit the text, to write and check code for the experiments and the
design library, and to search and verify the literature. The authors
directed this work, checked the results and derivations, and take full
responsibility for the content of the article.

\section*{Supplementary Material}
The online supplement contains the proofs of the new numbered results, the
details of every experiment, and further tables and figures. The design
library, the code that constructs and certifies it, and a seeded script for
every table and figure are released as an open-source Python package
(Section~\ref{S-sec:software} of the supplement).

\if0\blind
{
\section*{Acknowledgments and Funding}
Huo was partially supported by the National Science Foundation under
Grant 2229876, the A. Russell Chandler III Chair Professorship, the
NIH-sponsored Georgia Clinical and Translational Science Alliance
(UL1TR002378), and the Georgia Department of Transportation. Ni was partially supported by the Myers and
Stauffer grant.
} \fi

\bibliographystyle{agsm}
\bibliography{refs}

\clearpage
\begin{center}{\Large\bfseries Supplementary Material}\end{center}

\setcounter{section}{0}\renewcommand{\thesection}{S\arabic{section}}
\setcounter{equation}{0}\renewcommand{\theequation}{S\arabic{equation}}
\setcounter{table}{0}\renewcommand{\thetable}{S\arabic{table}}
\setcounter{figure}{0}\renewcommand{\thefigure}{S\arabic{figure}}
\setcounter{result}{0}\counterwithin*{result}{section}

This supplement contains the proofs of the new results of the main paper,
the details and supporting tables of every experiment, and an
overview of the software release. Numbering continues that of the main
paper: a reference such as ``Theorem~\ref{thm:variance}'' or
``Section~\ref{sec:method}'' points to the main paper, and every section,
equation, table and figure number prefixed by ``S'' belongs to this
supplement. Results that are new are proved here under the numbers they
carry in the main paper; results that are known are stated in the main paper
with references, and their proofs are not repeated. Two lemmas on the coefficients of $\Phi$ (Lemmas~\ref{S-lem:coef}
and~\ref{S-lem:cm}), the result on polynomial kernels
(Proposition~\ref{S-prop:polycert}) and the limiting efficiency at $n=p$
(Proposition~\ref{S-prop:efflimit}) are stated in full here, where they are
proved; the main paper summarizes them.

\newpage
\section*{Reader's guide}

For each section, the table gives its contents, the parts of the main paper
it supports, and when to read it.

\begin{center}
\small
\renewcommand{\arraystretch}{1.15}
\begin{tabular}{@{}>{\raggedright\arraybackslash}p{0.08\textwidth}>{\raggedright\arraybackslash}p{0.34\textwidth}>{\raggedright\arraybackslash}p{0.22\textwidth}>{\raggedright\arraybackslash}p{0.25\textwidth}@{}}
\toprule
Section & Contents & Supports in the main paper & Read it to \\
\midrule
\ref{S-sec:proofs3} & Sources for the variance identity (Theorem~\ref{thm:variance}) and the
Delsarte--Yudin bound (Theorem~\ref{thm:dy})
& Section~\ref{sec:method}
& find where these known results are proved \\
\addlinespace
\ref{S-sec:proofs4} & Proofs of the new results of Section~\ref{sec:theory}: one design for every
statistic, the tight-frame condition, the coefficients of $\Phi$ in the
normalization used here, the closed-form certificate, polynomial kernels,
sliced $W_2$ between a distribution and its translate, and the limiting
efficiency; the range of the closed-form certificate
& Section~\ref{sec:theory}
& verify a theorem, or see how far the closed-form bound reaches \\
\addlinespace
\ref{S-sec:extra} & Why even certificates suffice; uniqueness of the simplex frame; how the linear programming certificate is made rigorous (grid, margin, repair) and how it compares with the semidefinite relaxation; when orthogonal coupling helps
& Sections~\ref{sec:algorithm}, \ref{sec:certificate} and~\ref{sec:harmonics}
& reproduce a certificate, or see why a simpler bound would not do \\
\addlinespace
\ref{S-sec:libentry}--\ref{S-sec:tightframedetails} & What a library entry records; certified optimality gaps of selected entries (Table~\ref{S-tab:certified}); the variance ratio at fixed $n/p$
and the budget table; the rate of decay in $n$ (Figure~\ref{S-fig:variance});
the variance of the equispaced design at $p=2$; the limits
of the certificate; the energy minimizer against the best tight frame
& Sections~\ref{sec:library}, \ref{sec:uniform}, \ref{sec:closedform}, \ref{sec:ratio}
and~\ref{sec:numvar}
& use the library, choose $n$, or check a number about the designs and their certificates \\
\addlinespace
\ref{S-sec:powerdetails}--\ref{S-sec:timingdetails} & Models, parameters, seeds and full results of the statistical studies:
two-sample testing, model validation, the pulsar data, sliced
Wasserstein distances, the variance decomposition and the cost of one
evaluation
& Sections~\ref{sec:power}--\ref{sec:sliced}
& rerun an experiment, or see the results behind a summary in the main paper \\
\addlinespace
\ref{S-sec:software} & Contents of the software release
& Supplementary Material statement
& use the library and code \\
\bottomrule
\end{tabular}
\end{center}

\section{Sources for Section~\ref{sec:method} of the main paper}
\label{S-sec:proofs3}

Both results of Section~\ref{sec:method} of the main paper that are not new
are stated there with their sources. The variance identity
(Theorem~\ref{thm:variance}) is the worst-case-error formula for equal-weight
integration rules on the sphere \citep[Proposition~11]{brauchart2014qmc},
with the reproducing kernel replaced by the rotation-averaged kernel of one
integrand; \citet{teng2015spherical} and
\citet[Proposition~4]{petrovic2026repulsive} give special cases. The
Delsarte--Yudin bound (Theorem~\ref{thm:dy}) is the linear programming bound
of \citet{delsarte1977spherical} in the energy form of
\citet{yudin1992minimum}; \citet[Section~8]{cohn2007universally} treat it on
projective spaces, the setting of lines used here.

\section{Proofs for Section~\ref{sec:theory} of the main paper}
\label{S-sec:proofs4}

\subsection{One design for every statistic, and the tight-frame condition}

\begin{proof}[Proof of Proposition~\ref{prop:uniform}]
By Theorem~\ref{thm:variance}, $\Phi$ depends on $(u,u')$ only through
$u^\top u'$. The closed form \eqref{eq:phi} follows from an identity for a
bivariate normal pair. Let $z\sim N(0,I_p)$ be standard Gaussian in $\R^p$; then $w=z/\|z\|\sim\sigma$ is
independent of $\|z\|$. Since $\E\|z\|^2=p$, we have
$\E|u^\top z||u'^\top z|=p\,\Phi(r)$. Moreover $(u^\top z,u'^\top z)$ is a
standard bivariate normal pair $(X,Y)$ with correlation $r$, for which
$\E|XY|=\tfrac2\pi(\sqrt{1-r^2}+r\arcsin r)$. The derivative follows because
the two $r/\sqrt{1-r^2}$ terms cancel. For $v\ne0$ let $\hat v=v/\|v\|$.
Then $Q^\top\hat v\sim\sigma$, so the kernel of $h_v$ is
$\|v\|^2\Phi/\kappa_p^2$ whatever $v$ is. The variance bound is
Cauchy--Schwarz applied to $\widehat S-S=\sum_ac_a(\|v_a\|_{QU}-\|v_a\|)$. It
uses the scaling $\|v\|_{QU}-\|v\|=\|v\|(\|\hat v\|_{QU}-1)$.
\end{proof}

\begin{proof}[Proof of Proposition~\ref{prop:tightframe}]
Degree-two harmonics are traceless quadratic forms. Hence
$Z_2(u,v)=d_2P^{(p)}_2(u^\top v)=a_p\bigl((u^\top v)^2-\tfrac1p\bigr)$ with
$a_p=d_2p/(p-1)>0$. So $M_2=d_2^{-1}\|\sum_i\mathbf{Y}_2(u_i)\|^2$ vanishes
exactly when $\sum_i\bigl(u_iu_i^\top-\tfrac1pI_p\bigr)=0$. For
$\lambda_2$ (Lemma~\ref{S-lem:coef}), note that the density of $t=u^\top v$ is
proportional to
$(1-t^2)^{(p-3)/2}$, and that $P^{(p)}_2(t)=(pt^2-1)/(p-1)$. Substituting
$y=t^2$ in the defining Beta integrals gives $\E|t|^3/\E|t|=2/(p+1)$. With
$\E|t|=\kappa_p$, therefore,
\[
  \lambda_2 \;=\; \E\Bigl[|t|\,\frac{pt^2-1}{p-1}\Bigr]
  \;=\; \frac{p\cdot\frac{2\kappa_p}{p+1}-\kappa_p}{p-1}
  \;=\; \frac{\kappa_p}{p+1}\;>\;0. \qedhere
\]
\end{proof}

\subsection{The Gegenbauer coefficients of \texorpdfstring{$\Phi$}{Phi}}
\label{S-sec:coefdetails}

Section~\ref{sec:coef} of the main paper summarizes the two lemmas stated
and proved here.
The expansion of $\Phi$ that the certificate needs is available in closed
form. Write $Z_k(u,v)=d_kP^{(p)}_k(u^\top v)$ for the reproducing kernel of
$\mathcal{H}_k$, where $d_k=\dim\mathcal{H}_k$; it is the kernel of the
orthogonal projection onto $\mathcal{H}_k$, so that
$\int Z_k(u,v)f(v)\,d\sigma(v)=f(u)$ for every $f\in\mathcal{H}_k$. Let
$\lambda_k=\E[|t|P^{(p)}_k(t)]$, where $t=u^\top v$
for a fixed unit vector $u$ and $v\sim\sigma$.
By the Funk--Hecke formula \citep{muller1966spherical}, which states that an
integral operator whose kernel depends only on $u^\top v$ acts on each
$\mathcal{H}_k$ as multiplication by a constant, $\lambda_k$ is that
constant (the eigenvalue) for the kernel $|u^\top v|$.
Since the operator associated with $\Phi$ is its square,
Theorem~\ref{thm:transfer} of the main paper gives $\Phi=\sum_k\lambda_k^2Z_k$.

\begin{lemma}[Coefficients]
\label{S-lem:coef}
The eigenvalues $\lambda_k$ vanish for odd $k$. Since $\Phi$ is
even, its Gegenbauer expansion takes the form $\Phi(r)=\sum_{j\ge0}\varphi_{2j}P^{(p)}_{2j}(r)$, where $\varphi_{2j}=\widehat\Phi_{2j}$ in the notation of Section~\ref{sec:certificate} of the main paper. 
The coefficients satisfy $\varphi_{2j}=d_{2j}\lambda_{2j}^2\ge0$, $j\ge0$. 
Moreover, 
$\lambda_0=\kappa_p$, and for $j\ge1$
\begin{equation}
\label{S-eq:lambda}
  \lambda_{2j}
  \;=\;(-1)^{j-1}\,
  \frac{\Gamma\bigl(\tfrac p2\bigr)\,\Gamma\bigl(j-\tfrac12\bigr)}
       {2\pi\,\Gamma\bigl(j+\tfrac{p+1}{2}\bigr)} .
\end{equation}
In particular $\varphi_0=\kappa_p^2$, $\sum_k\varphi_k=\Phi(1)=1/p$,
$\lambda_2=\kappa_p/(p+1)$, and
\begin{equation}
\label{S-eq:phidecay}
  \varphi_{2j}\;\sim\;\frac{c_p}{2\pi}\,j^{-4},
  \qquad
  c_p=\frac{\Gamma(p/2)}{\sqrt\pi\,\Gamma\bigl(\tfrac{p-1}{2}\bigr)} ,
\end{equation}
where $c_p$ is the normalizing constant of the density of $t=u^\top v$.
\end{lemma}

\begin{proof}[Proof of Lemma~\ref{S-lem:coef}]
The function $\Phi(u^\top u')=\int_{\sph}|u^\top v|\,|u'^\top v|\,d\sigma(v)$
is a Gram kernel. Substitute the Funk--Hecke expansion
$|u^\top v|=\sum_k\lambda_kZ_k(u,v)$, and use the reproducing identity
\[
  \int_{\sph} Z_k(u,v)\,Z_{k'}(u',v)\,d\sigma(v)\;=\;\delta_{kk'}\,Z_k(u,u'),
\]
in which $\delta_{kk'}$ is the Kronecker delta. This gives
$\Phi=\sum_k\lambda_k^2Z_k$, that is, $\varphi_k=d_k\lambda_k^2\ge0$. So
$\Phi$ is positive definite on $\sph$, as Theorem~\ref{thm:variance} also guarantees. Odd $k$ vanish because $|t|$ is even, $P_k^{(p)}(t)$ is odd, and the distribution of $t$ is symmetric.

The multipliers $\lambda_k$ of $|t|$ are classical
\citep{bourgain1988projection,bach2017breaking}; we derive them in the
normalization used here. For \eqref{S-eq:lambda}, put $\nu=(p-2)/2$; for $p=2$, read what follows as the
limit $\nu\to0$. Write $C^\nu_k$ for the Gegenbauer polynomial of degree $k$
in its classical normalization, so that $P^{(p)}_k=C^\nu_k/C^\nu_k(1)$. We use
Rodrigues' formula
\[
  (1-t^2)^{\nu-1/2}C^\nu_k(t)
  =\frac{(-1)^k}{2^kk!}\,
   \frac{\Gamma(\nu+\frac12)\,\Gamma(k+2\nu)}
        {\Gamma(2\nu)\,\Gamma(k+\nu+\frac12)}\,
   \frac{d^k}{dt^k}(1-t^2)^{k+\nu-1/2}.
\]
Set $\chi(t)=(1-t^2)^{k+\nu-1/2}$. Its first $k-1$ derivatives vanish at
$\pm1$, so integrating by parts twice eliminates both boundary terms. The
corner of $|t|$ at the origin, however, leaves an interior contribution:
$\int_{-1}^1|t|\chi^{(k)}\,dt=-\int_{-1}^1\mathrm{sgn}(t)\,\chi^{(k-1)}\,dt
 =2\chi^{(k-2)}(0)$ for $k\ge2$. For $k=2j$, the value $\chi^{(2j-2)}(0)$ is
$(2j-2)!$ times the coefficient of $t^{2j-2}$ in $(1-t^2)^{2j+\nu-1/2}$,
namely $(-1)^{j-1}\binom{2j+\nu-1/2}{j-1}$. Collecting the Gamma factors and
dividing by $C^\nu_{2j}(1)$ yields
$\lambda_{2j}=(-1)^{j-1}2\Gamma(\tfrac p2)(2j-2)!\big/
 \bigl(\sqrt\pi\,4^j(j-1)!\,\Gamma(j+\tfrac{p+1}2)\bigr)$. The Legendre
duplication formula $(2j-2)!=2^{2j-2}\pi^{-1/2}\Gamma(j-\tfrac12)\Gamma(j)$
turns this into \eqref{S-eq:lambda}. Setting $j=1$ recovers
$\lambda_2=\kappa_p/(p+1)$ of Proposition~\ref{prop:tightframe}, and
$\sum_k\varphi_k=\Phi(1)=1/p$ is Parseval's identity. Finally
$\Gamma(j-\frac12)/\Gamma(j+\frac{p+1}2)\sim j^{-(p+2)/2}$ and
$d_{2j}\sim2^{p-1}j^{p-2}/\Gamma(p-1)$ give \eqref{S-eq:phidecay}.
\end{proof}

The decay \eqref{S-eq:phidecay} is $k^{-4}$ in \emph{every} dimension. At $p=2$
it gives the variance of the equispaced design as
$\tfrac{\zeta(4)}{8}n^{-4}+O(n^{-6})$, with $\zeta$ the Riemann zeta function
(Section~\ref{S-sec:p2check}). As a function of $r^2$,
$\Phi$ also has all Taylor coefficients positive, which is what the Hermite
construction of Section~\ref{sec:certificate} of the main paper requires.

\begin{lemma}[Absolute monotonicity]
\label{S-lem:cm}
For $x=r^2\in[0,1]$,
\begin{equation}
\label{S-eq:taylor}
  \Phi(r)\;=\;\frac{2}{\pi p}\Bigl[\,1+\sum_{m\ge1}e_mx^m\Bigr],
  \qquad
  e_m=\frac{(2m-2)!}{2\cdot4^{\,m-1}(2m-1)\,(m-1)!\,m!}\;>\;0 .
\end{equation}
Consequently $\Phi$, as a function of $\tau=2r^2-1$, is \emph{absolutely
monotone} on $[-1,1)$: it and all its derivatives are nonnegative there, and
$\Phi$ is continuous at $\tau=1$, where its derivatives of order two and
higher diverge, because $e_m$ decays only like $m^{-5/2}$.
Equivalently, $\Phi$ is \emph{completely monotonic} in $y=1-r^2$: its
derivatives in $y$ alternate in sign, $(-1)^m d^m\Phi/dy^m\ge0$.
\end{lemma}

\begin{proof}[Proof of Lemma~\ref{S-lem:cm}]
We have $\sqrt x\arcsin\sqrt x=\sum_{m\ge0}c_mx^{m+1}$ with
$c_m=\frac{(2m)!}{4^m(m!)^2(2m+1)}$, and
$\sqrt{1-x}=1-\sum_{m\ge1}\gamma_mx^m$ with
$\gamma_m=\frac{(2m-2)!}{2^{2m-1}m!(m-1)!}$. Substituting both into
$\Phi=\frac{2}{\pi p}(\sqrt{1-x}+\sqrt x\arcsin\sqrt x)$ gives
$e_m=c_{m-1}-\gamma_m$. Factoring,
\[
  e_m=\frac{(2m-2)!}{4^{m-1}(m-1)!\,m!}\Bigl[\frac{m}{2m-1}-\frac12\Bigr]
     =\frac{(2m-2)!}{2\cdot4^{m-1}(2m-1)\,(m-1)!\,m!}>0 .
\]
Since $x=(1+\tau)/2$ and the series converges for $x<1$, all
$\tau$-derivatives of $\Phi$ are nonnegative on $[-1,1)$. Let $y=1-r^2$ be the squared chordal distance. Since $x=1-y$,
$(-1)^m d^m\Phi/dy^m\ge0$. Summing \eqref{S-eq:taylor} at $x=1$ gives the
consistency check $\sum_me_m=\pi/2-1$.
\end{proof}

\subsection{Proofs of the closed-form certificates}

\begin{proof}[Proof of Theorem~\ref{thm:etf}]
Take $g(r)=\Phi(\alpha)+b\,(2r^2-2\alpha^2)$ with
$b=\arcsin(\alpha)/(2\pi p\,\alpha)>0$, read as its limit $1/(2\pi p)$ at
$\alpha=0$. This $g$ is the tangent to $\Phi$ at $\tau=2\alpha^2-1$, in the
variable $\tau$. Convexity of $\Phi$ in $\tau$ (Lemma~\ref{S-lem:cm}) gives
(C1). The convexity is strict, since
$d^2\Phi/d\tau^2\ge\frac{2}{\pi p}\cdot\frac{e_2}{2}>0$ on all of $[-1,1]$.
Since $r^2=\bigl((p-1)P^{(p)}_2(r)+1\bigr)/p$, the only nonzero coefficient
above $k=0$ is $g_2=2b(p-1)/p>0$, which gives (C2). Also
$g_0=\Phi(\alpha)+b(2/p-2\alpha^2)$ and $g(1)=\Phi(\alpha)+b(2-2\alpha^2)$. Then
\[
  n^2g_0-n\,g(1)
  \;=\;n(n-1)\Phi(\alpha)+2b\Bigl[\tfrac{n^2}{p}-n-\alpha^2n(n-1)\Bigr],
\]
and the bracket vanishes precisely at $\alpha=\alpha_W$, which proves
\eqref{eq:etfbound}. For equality, Theorem~\ref{thm:dy}(i) forces
$|u_i^\top u_j|=\alpha_W$ for all $i\ne j$, because by strict convexity the
tangent touches $\Phi$ only at $\tau=2\alpha_W^2-1$. Condition (ii), with
$g_2>0$, forces $M_2=0$, which by Proposition~\ref{prop:tightframe} is the
tight-frame condition. Conversely, an equiangular tight frame has $\mathcal{K}=n(n-1)\Phi(\alpha_W)$ by definition.
\end{proof}

\begin{remark}[Range of the degree-two certificate]
\label{S-rem:degtwo}
The bound of Theorem~\ref{thm:etf} improves on the trivial bound $\Var_Q\ge0$
only while $n(n-1)\Phi(\alpha_W)>n^2\kappa_p^2-n/p$. This fails from
$n=4,8,21,84,2113$ onwards at $p=2,3,5,10,50$, respectively. Gerzon's bound caps a real
equiangular tight frame at $n\le p(p+1)/2$, that is, at $3,6,15,55,1275$. The
closed form therefore stays informative across the entire range in which it
could be tight. Beyond that range, the Hermite and linear-programming routes
of Section~\ref{sec:certificate} of the main paper take over.
\end{remark}

\subsection{Polynomial kernels}

\begin{proposition}[Polynomial kernels are self-certifying]
\label{S-prop:polycert}
Let $h\in L^2(\sigma)$ be an integrand whose kernel $K$, defined in
\eqref{eq:kerneldef}, is a polynomial in $r$. Then the choice $g=K$ in
Theorem~\ref{thm:dy} gives the bound $\Var_Q\ge0$, attained exactly by the
designs with $M_k(U)=0$ for every $k\ge1$ with $\widehat K_k>0$; no grid,
margin or repair is needed.
\end{proposition}

\begin{proof}[Proof of Proposition~\ref{S-prop:polycert}]
Apply Theorem~\ref{thm:dy} with $F=K$ and $g=K$.
Condition (C1) holds with equality, and (C2) holds because $\widehat K_k=\|h_k\|^2\ge0$ for $k\ge1$ by Theorem~\ref{thm:transfer}. 
Hence $\mathcal K_K(U)\ge n^2\widehat K_0-nK(1) =n^2T^2-nK(1)$ for every design, where the equality follows from $\widehat K_0=T^2$ (Theorem~\ref{thm:transfer}).
Substituting this bound into \eqref{eq:genvar} gives $\Var_Q(\widehat T)\ge0$.

Equality condition (i) of Theorem~\ref{thm:dy}
holds identically since $g=K$. Thus equality holds
if and only if condition (ii) is satisfied, namely,
$M_k(U)=0$ for every $k\ge1$ with $\widehat K_k>0$.
\end{proof}

The same choice $g=K$ is admissible for every kernel, but it gives only
$\Var_Q\ge0$. For a kernel that is not a polynomial, infinitely many
$\widehat K_k$ are positive, and a finite design cannot in general make all
the corresponding $M_k$ vanish, so this bound is typically not attained. For a polynomial
kernel only finitely many moments must vanish, so the bound is attained
whenever a design with those moments equal to zero exists. Existence is not
automatic: for $h(u)=(u^\top v)^2$ it requires $M_2(U)=0$, a unit-norm tight
frame, and there is none when $n<p$.

\subsection{Sliced \texorpdfstring{$W_2$}{W2} between a distribution and its translate}
\label{S-sec:sw2translation}

For instance I-3 of the main paper the integrand is $h(u)=(u^\top\delta)^2$.
Since $P^{(p)}_2(t)=(pt^2-1)/(p-1)$, this quadratic integrand has harmonic
content only in degrees $0$ and $2$. By Theorem~\ref{thm:transfer},
therefore,
\begin{equation}
\label{S-eq:sw2kernel}
  K(r) \;=\; \|\delta\|^4\Bigl[\frac{1}{p^{2}}
       + \frac{2(p-1)}{p^{2}(p+2)}\,P^{(p)}_2(r)\Bigr],
  \qquad T=\frac{\|\delta\|^2}{p} .
\end{equation}
The kernel is a polynomial, so Proposition~\ref{S-prop:polycert} applies: for
$\delta\ne0$, $\Var_Q=0$ exactly when $M_2(U)=0$, that is, by
Proposition~\ref{prop:tightframe}, exactly when $U$ is a unit-norm tight
frame. Such a frame exists for every $n\ge p$: the minimizers of the frame
potential $\sum_{i,j}(u_i^\top u_j)^2$ over $n$ unit vectors are exactly the
unit-norm tight frames \citep{benedetto2003finite}. Explicit examples are an
orthonormal basis at $n=p$ and a union of independently rotated orthonormal
bases when $p$ divides $n$. Hence so the certificate closes at every $n\ge p$, and by
Corollary~\ref{cor:exact} the estimator returns $\SW_2^2$ exactly from $p$
directions in every dimension. For $n$ i.i.d.\ uniform directions,
Proposition~\ref{prop:mc} and \eqref{S-eq:sw2kernel} give the variance
$(K(1)-T^2)/n=2(p-1)\|\delta\|^4/(p^2(p+2)n)$, so the relative root mean
squared error is $\sqrt{2(p-1)/((p+2)n)}$.

\subsection{Limiting efficiency}

Section~\ref{sec:ratio} of the main paper quotes the limit of the variance
ratio at $n=p$; it is the following proposition.

\begin{proposition}[Limiting efficiency]
\label{S-prop:efflimit}
Let $\Var_{\mathrm{iid}}=\Var_\sigma(h_v)/n$ be the i.i.d.\ variance of
Proposition~\ref{prop:mc}, let $n=p$, let $U$ be an orthonormal basis, which by
Corollary~\ref{cor:northo} is optimal, and let $\Var_Q=\Var_Q(\|v\|_{QU})$ for a unit
vector $v$. Then, as $p\to\infty$,
\[
  \begin{gathered}
  \Var_Q \;=\; \frac{\pi-3}{2p} + O(p^{-2}),
  \qquad
  \Var_{\mathrm{iid}} \;=\; \frac{\tfrac\pi2-1}{p} + O(p^{-2}), \\[4pt]
  \text{so}\qquad
  \frac{\Var_{\mathrm{iid}}}{\Var_Q} \;\longrightarrow\; \frac{\pi-2}{\pi-3}
  \;\approx\; 8.0625 .
  \end{gathered}
\]
\end{proposition}

\begin{proof}[Proof of Proposition~\ref{S-prop:efflimit}]
By Corollary~\ref{cor:northo}, $\mathcal{K}=2p(p-1)/(\pi p)=2(p-1)/\pi$ at
$n=p$. So by \eqref{eq:var}, $\Var_Q=\bigl(1+2(p-1)/\pi\bigr)/(p^2\kappa_p^2)-1$.
The expansion $\Gamma(z)/\Gamma(z+\tfrac12)=z^{-1/2}\bigl(1+\tfrac{1}{8z}+O(z^{-2})\bigr)$
gives $\kappa_p^2=\tfrac{2}{\pi p}\bigl(1+\tfrac{1}{2p}+O(p^{-2})\bigr)$. Hence
$p^2\kappa_p^2=2p/\pi+1/\pi+O(p^{-1})$, and
\[
  \Var_Q=\frac{1+2p/\pi-2/\pi}{2p/\pi+1/\pi}-1+O(p^{-2})
        =\frac{1-3/\pi}{2p/\pi+1/\pi}+O(p^{-2})
        =\frac{\pi-3}{2p}+O(p^{-2}).
\]
Proposition~\ref{prop:mc} with $h(u)=|u^\top v|/\kappa_p$ gives
$\Var_{\mathrm{iid}}=(1/(p\kappa_p^2)-1)/p$ and
$1/(p\kappa_p^2)=\tfrac\pi2+O(p^{-1})$. Dividing the two expansions gives
the limit.
\end{proof}

\begin{remark}[The next term of the limiting efficiency]
Carrying the expansions in the proof one order further gives
\[
  \frac{\Var_{\mathrm{iid}}}{\Var_Q}
  =\frac{\pi-2}{\pi-3}\Bigl(1+\frac{a}{p}\Bigr)+O(p^{-2}),
  \qquad
  a=\frac{10-3\pi}{4(\pi-2)(\pi-3)}\approx0.8897,
\]
which agrees with the exact ratio, $8.0632$, at $p=10^4$.
\end{remark}

\section{Further details for Sections~\ref{sec:method} and~\ref{sec:theory} of the main paper}
\label{S-sec:extra}

\subsection{Even certificates suffice}
\label{S-sec:evencert}

Section~\ref{sec:certificate} of the main paper restricts the certificate to even functions $g$, with $g(-t)=g(t)$. To see why this loses nothing, consider any admissible $g$ and define its even part by
$\tilde g(t)=\tfrac12\bigl(g(t)+g(-t)\bigr)$.
Since $\Phi$ is even, $\tilde g$ satisfies (C1).
It also satisfies (C2), because the even-degree Gegenbauer coefficients of $g$ remain unchanged while the odd-degree coefficients become zero.
Moreover, $\tilde g_0=g_0$ and $\tilde g(1)\le g(1)$, since
$P_k^{(p)}(-1)=(-1)^k$ and $g_k\ge0$ for $k\ge1$ imply $g(-1)\le g(1)$.
Consequently, $n^2\tilde g_0-n\tilde g(1)\ge n^2g_0-ng(1)$.
Thus, replacing any admissible $g$ by its even part cannot weaken the lower bound \eqref{eq:dy}.

\subsection{The Hermite certificate}
\label{S-sec:hermite}

A Hermite certificate satisfies (C1) by a theorem, so only finitely many
coefficients remain to be checked. We follow
\citet{levenshtein1998universal} and \citet{boyvalenkov2016universal}. Let
$t_1<\dots<t_s$ be the distinct values of $|u_i^\top u_j|$, $i\ne j$, and put
$\tau_m=2t_m^2-1$. Let $g$ be the Hermite interpolant of $\Phi$ as a function of $\tau=2r^2-1$,
which matches the value and first derivative of $\Phi$ at every $\tau_m$.
On $[-1,1)$, where $\Phi$ is infinitely differentiable in $\tau$,
Lemma~\ref{S-lem:cm} gives
$\Phi-g=\Phi^{(2s)}(\xi)\prod_m(\tau-\tau_m)^2/(2s)!\ge0$, where
$\Phi^{(2s)}$ is the derivative of order $2s$ in $\tau$ and $\xi\in[-1,1)$
lies between $\tau$ and the nodes (all of which are below $1$, since the
$t_m$ are inner products of distinct lines). Both $\Phi$ and $g$ are
continuous at $\tau=1$, so $\Phi-g\ge0$ there too. Hence (C1) holds identically, and only (C2) has to be checked, which means
inspecting $2s-1$ numbers. Then $U$ is a global minimizer as soon as $M_k=0$
for every $k\ge1$ with $g_k>0$. This route proves a design optimal when its
inner products take few values; Theorem~\ref{thm:etf} of the main paper is the case $s=1$.

\subsection{The linear programming certificate: grid, margin and repair}
\label{S-sec:lprepair}

We optimize over even polynomials $g$ of degree at most $2D$, enforcing (C1) on a finite grid, and then bound $\max(g-\Phi)$ over all of $[0,1]$. With $L=1/p+\sum_{k\ge1}|g_k|\,k(k+p-2)/(p-1)$, which bounds $|g'-\Phi'|$ because $|\Phi'|\le1/p$ and $|P_k^{(p)\prime}|\le k(k+p-2)/(p-1)$, a point in an interval of length $h$ exceeds the larger endpoint value by at most $Lh/2$. Starting from a uniform grid, we split into sixteen every interval whose bound (larger endpoint value $+Lh/2$) could exceed the largest value found so far by more than $10^{-9}$, and repeat until no such interval remains; then $\max(g-\Phi)$ is at most that largest value plus $10^{-9}$. We add $10^{-12}(1+\sum_k|g_k|)$ for floating-point error in evaluating $g-\Phi$. This allowance is generous but is not interval arithmetic. The repair below makes the bound valid for whatever coefficients the linear program returns, so its feasibility tolerance does not matter.
We then repair any remaining constraint violations. 
A pointwise violation bounded by $\varepsilon$ is removed by replacing $g$ with $g-\varepsilon$, which reduces the lower bound by $(n^2-n)\varepsilon$.
Similarly, a negative Gegenbauer coefficient $g_k$ is eliminated by replacing $g$ with $g-g_kP_k^{(p)}-|g_k|$.
Since $P_k^{(p)}(t)\le1$ on $[-1,1]$, this correction preserves (C1), leaves $g(1)$ unchanged, and reduces
the lower bound by $n^2|g_k|$.
In our computations, the LP bound shows little further improvement beyond $D=8$.
For cases without a closed-form certificate, this approach provides the certified lower bounds used
to evaluate the designs in our library.

The constant certificate is the baseline. Since $\Phi(t)\ge\Phi(0)$ for all $t\in[-1,1]$, the constant function $g(t)=\Phi(0)$ satisfies
(C1) and (C2). The Delsarte--Yudin theorem then gives the lower bound $\mathcal K(U)\ge n(n-1)\Phi(0)$.
The standard route to lower bounds for quadratic problems over unit vectors is semidefinite relaxation
\citep{goemans1995improved,nesterov1998semidefinite}.
In our setting, a Gram-matrix relaxation optimizes over $G=U^\top U$ while dropping the constraint $\operatorname{rank}(G)\le p$.
The resulting bound is again $n(n-1)\Phi(0)$, corresponding to $n$ mutually orthogonal directions.
Such a configuration is feasible only when $n\le p$, so the bound cannot be attained when $n>p$ (Table~\ref{S-tab:certified}). 
In contrast, the Delsarte--Yudin approach incorporates the dimension through the Gegenbauer polynomials
$P_k^{(p)}$, allowing stronger certificates that can establish global optimality.

\subsection{The regular simplex is the only tight frame of \texorpdfstring{$p+1$}{p+1} vectors}
\label{S-sec:simplex}

Up to rotation and sign flips, the regular simplex is the unique unit-norm tight frame of $p+1$ vectors in $\R^p$.
    Indeed, the Gram matrix of such a frame is $\frac{p+1}{p}(I_{p+1}-ww^\top)$ for some unit vector $w\in\R^{p+1}$.
    Its unit diagonal forces $|w_i|=(p+1)^{-1/2}$, so after sign flips every off-diagonal entry is $-1/p$.

\subsection{When orthogonal coupling helps}
\label{S-sec:orthcoupling}

Theorem~\ref{thm:transfer} explains when \emph{orthogonal coupling}, the use of
a randomly rotated orthonormal basis as the $n=p$ directions, lowers the
variance and when it raises it. For an orthonormal basis at $n=p$, equations \eqref{eq:genvar} and \eqref{eq:transfer} of the main paper give
\[
  \Var_Q=\Bigl[K(1)-T^2+(p-1)\sum_{k\ge1}\|h_k\|^2P^{(p)}_k(0)\Bigr]\Big/p,
\]
which is
Proposition~4 of \citet{petrovic2026repulsive}. \citet{rowland2019orthogonal}
found integrands on which orthogonal coupling increases the variance. By
the formula above, compared with the i.i.d.\ variance $(K(1)-T^2)/p$, these
are the integrands with $\sum_{k\ge1}\|h_k\|^2P^{(p)}_k(0)>0$. Since $P^{(p)}_k(0)$ is negative at
$k=2,6,10,\dots$ and positive at $k=4,8,\dots$, on those integrands the
components $\|h_k\|^2$ at the second set of degrees outweigh what the basis
saves at the first.

\section{Details of the computational study}
\label{S-sec:details}

This section records the model, parameters and supporting tables of each
experiment of Section~\ref{sec:apps} of the main paper. Every experiment is
seeded, with its seeds and restart counts recorded in the software release,
so rerunning it reproduces every reported number except the timings and the
curves of Figure~\ref{S-fig:variance} at $p\ge3$, which come from an earlier
run of the same algorithm.

\subsection{What a library entry records}
\label{S-sec:libentry}

Each entry of the library of Section~\ref{sec:library} of the main paper
records the design, $\mathcal{K}(U)$ with its certified lower bound, the
variance with its bound, and the gain over i.i.d.\ directions. It also
records two properties of the point configuration that do not depend on the
integrand. The first is the \emph{strength} $t$: the largest odd integer with
$M_k(U)\le10^{-8}n^2$ for every even $k$ with $2\le k<t$. Then $\{\pm u_i\}$ is a
spherical $t$-design to that tolerance: by \eqref{eq:varharm} of the main
paper, $\Var_Q\le10^{-8}\Var_\sigma(h)$, that is, at most $10^{-8}n$ times
the i.i.d.\ variance, for every even polynomial integrand $h$ of degree at
most $t$. Zero variance (Corollary~\ref{cor:exact}) needs $M_k=0$ exactly,
which a floating-point design attains only to rounding. Algorithm~\ref{alg:energy} alone finds several of the optimal
configurations from random starts: at $(n,p)=(6,3)$ the icosahedral
configuration, to eleven digits, and at $(10,5)$ an equiangular tight
frame. Forty entries have $t=3$, and eleven have $t\ge5$. The second
property is the \emph{frame error} $\|\sum_iu_iu_i^\top-(n/p)I_p\|_F/(n/p)$,
where $\|\cdot\|_F$ is the Frobenius norm. It measures how far the design is from satisfying the tight-frame
condition \eqref{eq:tf} of Proposition~\ref{prop:tightframe}. Thirty-four
entries are tight frames to machine precision (frame error below
$10^{-12}$); two more, the certified-optimal entries at $(n,p)=(16,6)$ and
$(11,10)$, are stored to frame error about $10^{-9}$, and $52$ entries in all have
frame error below $10^{-3}$.

\subsection{Certified optimality gaps of selected library entries}
\label{S-sec:certtable}

Table~\ref{S-tab:certified} gives the certificate of
Section~\ref{sec:certificate} of the main paper on a cross-section of the
library; Section~\ref{sec:library} of the main paper summarizes it. The
semidefinite relaxation of Section~\ref{S-sec:lprepair} leaves gaps of $0.3\%$
to $21\%$ on the same designs (column ``SDP gap''), at least a hundred times
the gaps of the Delsarte--Yudin certificate.

\begin{table}[htbp]
\centering
\small
\caption{Certified optimality gap for library entries. ``Optimal'' means the
certificate closes to machine precision, and ETF stands for equiangular
tight frame. ``DY bound'' is the Delsarte--Yudin lower
bound on $\mathcal{K}$, ``rel.\ gap'' is $1-(\text{DY
bound})/\mathcal{K}(U)$ (shown as $0$ when below $10^{-15}$ in absolute value,
which is rounding), and $\Var_Q^{\text{LB}}$
is the variance bound it implies; ``SDP gap'' is the same relative gap for the
semidefinite relaxation bound $n(n-1)\Phi(0)$ of
Section~\ref{S-sec:lprepair}.}
\label{S-tab:certified}
\setlength{\tabcolsep}{3pt}
\begin{tabular}{rrrrrrrr}
\toprule
$p$ & $n$ & $\mathcal{K}(U)$ & DY bound & rel.\ gap & SDP gap & $\Var_Q/\Var_Q^{\text{LB}}$ & certified \\
\midrule
 2 &  8 &   21.939086 &   21.939086 & $0$                 & $0.188$ & $1.000$ & optimal (equisp.) \\
 2 & 16 &   95.753107 &   95.753107 & $0$                 & $0.202$ & $1.000$ & optimal (equisp.) \\
 2 & 64 & 1628.046286 & 1628.046286 & $0$                 & $0.212$ & $1.000$ & optimal (equisp.) \\
 3 &  4 &    2.689306 &    2.689306 & $0$                 & $0.053$ & $1.000$ & optimal (simplex) \\
 3 &  6 &    7.014128 &    7.014128 & $0$                 & $0.092$ & $1.000$ & optimal (icos.\ ETF) \\
 3 &  8 &   13.348525 &   13.346440 & $1.6\times10^{-4}$ & $0.110$ & $1.159$ & \\
 3 & 64 & 1002.670760 & 1002.670402 & $3.6\times10^{-7}$ & $0.147$ & $1.096$ & \\
 4 &  6 &    5.016639 &    5.015432 & $2.4\times10^{-4}$ & $0.048$ & $1.039$ & \\
 5 & 10 &   12.101877 &   12.101877 & $0$                 & $0.053$ & $1.000$ & optimal (ETF) \\
 5 & 64 &  563.243664 &  563.240002 & $6.5\times10^{-6}$ & $0.089$ & $1.092$ & \\
10 & 64 &  267.796596 &  267.791267 & $2.0\times10^{-5}$ & $0.041$ & $1.063$ & \\
20 & 60 &  114.599796 &  114.596998 & $2.4\times10^{-5}$ & $0.017$ & $1.026$ & \\
50 & 75 &   70.903870 &   70.903656 & $3.0\times10^{-6}$ & $0.003$ & $1.003$ & \\
\bottomrule
\end{tabular}
\end{table}

\subsection{Variance ratio at fixed \texorpdfstring{$n/p$}{n/p}, and the budget table}
\label{S-sec:ratiotable}

Section~\ref{sec:ratio} of the main paper claims that the gain over i.i.d.\
directions is governed by $n/p$ rather than by $p$. Table~\ref{S-tab:ratio} is
the evidence. Along each row the gain varies little with $p$, and down each
column it grows with $n/p$. For $p\le50$ and $n\ge p$ the design is the
library entry. These entries are therefore the figures the library
records, and they include most of the last column of
Table~\ref{S-tab:decomp}.
Table~\ref{S-tab:budget} inverts \eqref{eq:var}: given a tolerance on the
relative standard deviation of the surrogate norm, it lists the smallest
tabulated $n$ that meets it and the number of i.i.d.\ directions that the
same tolerance would require.

\begin{table}[htbp]
\centering
\small
\setlength{\tabcolsep}{4pt}
\begin{minipage}[t]{0.47\textwidth}
\centering
\caption{Variance ratio $\Var_{\mathrm{iid}}/\Var_Q$ of $n$ i.i.d.\ directions
to a variance-minimizing design at fixed $n/p$, where
$\Var_{\mathrm{iid}}=\Var_\sigma(h_v)/n$ (Proposition~\ref{prop:mc}). At
$n/p=0.5$ the design can do no better than an orthonormal set. A dash marks
a size not computed.}
\label{S-tab:ratio}
\begin{tabular}{lrrrrr}
\toprule
$n/p$ & $p=10$ & $20$ & $50$ & $100$ & $200$ \\
\midrule
$0.5$ & $1.65$ & $1.72$ & $1.75$ & $1.77$ & $1.77$ \\
$1$   & $8.81$ & $8.43$ & $8.21$ & $8.13$ & $8.10$ \\
$2$   & $10.40$ & $9.03$ & $8.39$ & $8.21$ & $8.14$ \\
$4$   & $14.34$ & $10.17$ & $8.65$ & $8.28$ & --- \\
\bottomrule
\end{tabular}
\end{minipage}\hfill
\begin{minipage}[t]{0.49\textwidth}
\centering
\caption{Choosing $n$ from a variance budget: the smallest tabulated $n$ whose
relative standard deviation of the surrogate norm meets the target, and the
number of i.i.d.\ directions the same target requires. ``Ratio'' is the
second of these numbers divided by the first.}
\label{S-tab:budget}
\begin{tabular}{lrrrrr}
\toprule
s.d. & $p$ & $n$ & achieved & $n$ (i.i.d.) & ratio \\
\midrule
$0.10$ &  $5$ &  $5$ & $0.094$ &   $43$ & $8.6$ \\
$0.05$ & $10$ & $20$ & $0.049$ &  $198$ & $9.9$ \\
$0.02$ & $50$ & $200$ & $0.018$ & $1388$ & $6.9$ \\
\bottomrule
\end{tabular}
\end{minipage}
\end{table}

\subsection{Rate of decay of the variance in \texorpdfstring{$n$}{n}}
\label{S-sec:slopesdetails}

\begin{figure}[htbp]
\centering
\begin{minipage}[b]{0.48\textwidth}
\centering
\includegraphics[width=\textwidth]{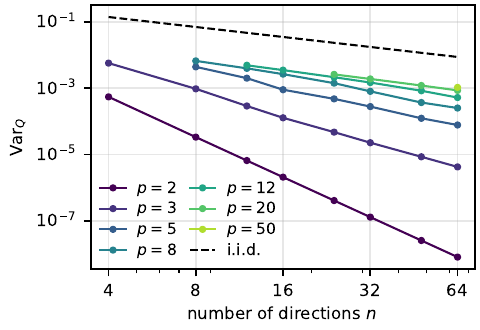}
\caption{Variance of the randomly rotated design estimator against $n$ for
several $p$; the dashed line is the dimension-free i.i.d.\ rate
$\Var\propto n^{-1}$. At $n=64$ the variance is $4.5\times10^5$,
$1.2\times10^3$, $30$, $15$, $9.8$ and $8.3$ times smaller than for i.i.d.\
directions at $p=2$, $3$, $8$, $12$, $20$ and $50$.
The curves at $p\ge3$ come from a run that predates the library.}
\label{S-fig:variance}
\end{minipage}\hfill
\begin{minipage}[b]{0.38\textwidth}
\centering
\makeatletter\def\@captype{table}\makeatother
\small
\begin{tabular}{rrr}
\toprule
$p$ & fitted & $-\frac{p+2}{p-1}$ \\
\midrule
2  & $-4.00$ & $-4.00$ \\
3  & $-2.45$ & $-2.50$ \\
5  & $-1.87$ & $-1.75$ \\
8  & $-1.78$ & $-1.43$ \\
12 & $-1.50$ & $-1.27$ \\
20 & $-1.17$ & $-1.16$ \\
\bottomrule
\end{tabular}
\caption{Fitted slope of $\log\Var_Q$ on $\log n$ over the largest half of
the $n$ range, against $-(p+2)/(p-1)$, twice the exponent of the smallest possible
worst-case error when $\|v\|$ is approximated by a multiple of
$\sum_i|u_i^\top v|$ (Section~\ref{sec:numvar} of the main paper).}
\label{S-tab:slopes}
\end{minipage}
\end{figure}

Figure~\ref{S-fig:variance} reports $\Var_Q$ from \eqref{eq:var} for the
variance-minimizing designs of Algorithm~\ref{alg:energy} (equispaced when $p=2$) against the i.i.d.\ baseline
of Proposition~\ref{prop:mc}; it is the source of the ratios quoted in
Section~\ref{sec:numvar} of the main paper. Table~\ref{S-tab:slopes} records
fitted slopes of $\log\Var_Q$ against $\log n$ over the largest half of the
$n$ range computed ($n\le64$), which contains as few as two points at
$p=20$ and three at $p=12$. At $p=2$ the slope agrees with $-(p+2)/(p-1)$
($-4.001$ against $-4$); at $p=20$ the two-point slope does too ($-1.175$
against $-1.158$), but at $p=5$, $8$ and $12$ the slopes are steeper than
$-(p+2)/(p-1)$, so the rate is not established in intermediate dimensions.
The exponent $-(p+2)/(p-1)$ is twice that of the best worst-case error when
$\|v\|$ is approximated by a multiple of $\sum_{i=1}^n|u_i^\top v|$
\citep{bourgain1989approximation,bourgain1993approximating}, of which
minimizing $\mathcal K(U)$ is the mean-square version; we know of no proof
for the mean-square version. If the rate holds, the gain over i.i.d.\
directions at fixed $p$ grows like $n^{3/(p-1)}$, which is not discernible
at $p\gtrsim50$.

The drift down the columns of Table~\ref{S-tab:ratio} is consistent with this
rate. If the optimal variance decays like
$n^{-(p+2)/(p-1)}$ against the dimension-free $n^{-1}$ of
Proposition~\ref{prop:mc}, then at fixed $p$ the gain grows like
$n^{3/(p-1)}$. Between $n/p=1$ and $n/p=4$, that predicts factors $1.59$,
$1.24$ and $1.09$ at $p=10$, $20$ and $50$. The table gives $1.63$, $1.21$
and $1.05$.

\subsection{The equispaced design at \texorpdfstring{$p=2$}{p=2}}
\label{S-sec:p2check}

The variance of the equispaced design at $p=2$ follows in closed form from
Lemma~\ref{S-lem:coef}. At $p=2$,
$\Gamma(j-\frac12)/\Gamma(j+\frac32)=4/(4j^2-1)$ collapses \eqref{S-eq:lambda}
to
\begin{equation}
\label{S-eq:p2coef}
  \lambda_{2j}=\frac{(-1)^{j-1}\,2}{\pi\,(4j^2-1)},
  \qquad
  \varphi_{2j}=\frac{8}{\pi^2(4j^2-1)^2} .
\end{equation}
The equispaced design $\theta_i=(i-1)\pi/n$ has
$M_k=\bigl|\sum_ie^{\mathrm{i}k\theta_i}\bigr|^2$. This equals $n^2$ when
$2n\mid k$, and $0$ for every other \emph{even} $k$. Only even $k$ enter
Theorem~\ref{thm:transfer}, which gives the variance
$\kappa_2^{-2}\sum_{l\ge1}\varphi_{2ln}$, that is,
\begin{equation}
\label{S-eq:p2const}
  \Var_Q\bigl(\|v\|_{QU}\bigr)
  \;=\;2\sum_{l\ge1}\bigl(4l^2n^2-1\bigr)^{-2}
  \;=\;\frac{\zeta(4)}{8}\,n^{-4}+\frac{\zeta(6)}{16}\,n^{-6}+O(n^{-8})
  \quad(p=2,\ \text{equispaced}),
\end{equation}
with $\zeta$ the Riemann zeta function.

By Corollary~\ref{cor:p2} of the main paper, which follows from
\citet{cohn2007universally}, the equispaced design is the global minimizer
of $\mathcal{K}$ in $\R^2$ for every $n$. The Hermite certificate of
Section~\ref{S-sec:hermite} confirms this numerically for
$n=2$, $3$, $4$, $5$, $6$, $8$, $12$, $16$, $24$, $32$, $48$, $64$, $96$ and
$128$, with certified relative gap at most $4\times10^{-16}$ in absolute
value.

\subsection{Limitations of the certificate}
\label{S-sec:certlimits}
\label{S-sec:fplimits}

The Delsarte--Yudin bounds we construct can be tight only on designs whose
inner products take few distinct values.
Condition (i) of that theorem forces every $|u_i^\top u_j|$, $i\ne j$, onto
the points where $g$ touches $\Phi$, and the functions $g$ we construct touch
$\Phi$ at only a few points. A minimizer whose inner products are spread over
many values therefore leaves a gap. At $(n,p)=(8,3)$ and $(6,4)$ the
remaining relative gap of about $2\times10^{-4}$ is real, and we do not know
whether the design or the bound is loose.

The second limitation is numerical. The certificate is computed in floating
point, and the variance is a difference of two large numbers. At $p=2$, $n=64$ the optimal variance is
$O(n^{-4})$, about $8\times10^{-9}$. By \eqref{eq:var}, an error $\Delta$ in
the lower bound on $\mathcal{K}$ moves the variance bound by
$\Delta/(n^2\kappa_p^2)$, and here $\mathcal{K}/(n^2\kappa_p^2)\approx0.98$.
A relative error of $10^{-8}$ in the energy bound therefore makes the
variance bound vacuous. Certifying the variance needs a relative precision
in $\mathcal{K}$ well below that, which only the exact Hermite route
delivers. That route certifies the equispaced design at $n=64$
outright; $n=64$ is among the values verified in Section~\ref{S-sec:p2check}.
This is why the library stores the equispaced design at $p=2$, as reported in
Table~\ref{S-tab:certified}. Algorithm~\ref{alg:energy} run
alone at this size converges to the right energy without reaching the exactly
symmetric configuration: its $2016$ pairwise inner products remain distinct.
The Hermite route then does not apply, and the linear programming route,
whose correction of violations between grid points costs
$O(n^2\varepsilon)$, certifies only a relative energy gap of $10^{-7}$
and cannot resolve a $10^{-8}$ variance.

\subsection{The energy minimizer against the best tight frame}
\label{S-sec:tightframedetails}

As Section~\ref{sec:certother} of the main paper states, the design
minimizing the energy of $\Phi$ is in general not a tight frame. This
subsection gives the evidence and the mechanism. Of the $99$ library entries,
$47$ have frame error above $10^{-3}$. This is not a convergence artifact.
At $(n,p)=(6,4)$ the energy is stable to $10^{-6}$ across $25$
restarts of $12\,000$ steps, while the frame error stays at
$1.9\times10^{-2}$. Table~\ref{S-tab:tightframe} compares two designs for each
$(n,p)$. The first is the unconstrained optimum: the best of $25$ restarts of
Algorithm~\ref{alg:energy}, with $12\,000$ steps each, at seed $0$. The
second is the best tight frame. We obtain it from the same restarts by
alternating a Riemannian step with a projection onto the tight-frame manifold
$\{\sum_iu_iu_i^\top=(n/p)I_p\}$. The moments $M_2$ and $M_4$ are those of
Theorem~\ref{thm:transfer}. In every row the constrained optimum has $M_2=0$
exactly and a strictly larger energy. The mechanism is \eqref{eq:varharm}.
Up to a design-independent constant, the energy is
$\sum_{k\ge2,\ k\ \mathrm{even}}\varphi_kM_k$ with every $\varphi_k>0$. The
optimum trades a small degree-two penalty for a larger
degree-four saving. At $(6,4)$ the comparison is a theorem, not only a
numerical observation.

\begin{proposition}[At $(6,4)$ no energy minimizer is a tight frame]
\label{S-prop:tf64}
Every unit-norm tight frame $U$ of six vectors in $\R^4$ has
$\mathcal K(U)\ge12\Phi(\sqrt3/4)+12\Phi(1/4)+6\Phi(0)=5.0166673$, with
equality for some tight frame. The library entry at $(6,4)$ has
$\mathcal K=5.0166395$. Hence no minimizer of $\mathcal K$ at $(6,4)$ is a
tight frame.
\end{proposition}

\begin{proof}
If $UU^\top=\tfrac32I_4$, then $U^\top U=\tfrac32(I_6-P)$, where $P$ is the
orthogonal projector onto the two-dimensional null space of $U$. The
diagonal of $U^\top U$ is one, so $P$ has diagonal $1/3$, and $P=W^\top W/3$
for a $2\times6$ matrix $W$ with unit columns $w_i$ and $WW^\top=3I_2$. For
$i\ne j$, $u_i^\top u_j=-w_i^\top w_j/2$, and $\Phi$ is even, so
$\mathcal K(U)=\sum_{i\ne j}f(w_i^\top w_j)$ with $f(s)=\Phi(s/2)$. With
$\tau=2s^2-1$, so that $s^2/4=(1+\tau)/8$, Lemma~\ref{S-lem:cm} writes $f$ as
a power series in $\tau$ with nonnegative coefficients that converges for
$|\tau|<7$; so $f$ is absolutely monotone in $\tau$ on $[-1,1]$. By the
argument of Corollary~\ref{cor:p2} of the main paper, six equispaced lines
minimize $\sum_{i\ne j}f(w_i^\top w_j)$ over all six lines in $\R^2$. Their
inner products are $\pm\sqrt3/2$, $\pm1/2$ and $0$, with $12$, $12$ and $6$
ordered pairs, which gives the bound. Equispaced lines form a unit-norm tight
frame of $\R^2$, and reversing the construction gives a tight frame $U$ that
attains it; the best tight frame of Table~\ref{S-tab:tightframe} has this
energy to $10^{-12}$. The library value, evaluated in double precision with
error far below $10^{-12}$, is smaller by $2.8\times10^{-5}$.
\end{proof}

\begin{table}[htbp]
\centering
\caption{Energy of $\Phi$ at the unconstrained optimum and at the best tight
frame, with the degree-two and degree-four moments of each; $25$ restarts of
$12\,000$ steps, seed $0$.}
\label{S-tab:tightframe}
\begin{tabular}{lrrrrrr}
\toprule
& \multicolumn{3}{c}{unconstrained optimum} & \multicolumn{3}{c}{best tight frame} \\
\cmidrule(lr){2-4}\cmidrule(lr){5-7}
$(n,p)$ & $\mathcal{K}$ & $M_2$ & $M_4$ & $\mathcal{K}$ & $M_2$ & $M_4$ \\
\midrule
$(6,4)$  & $5.016639$  & $1.1\times10^{-3}$ & $6.241$ & $5.016667$  & $0$ & $6.300$ \\
$(18,6)$ & $34.400103$ & $2.9\times10^{-3}$ & $5.947$ & $34.400245$ & $0$ & $6.071$ \\
\bottomrule
\end{tabular}
\end{table}

\subsection{The two-sample testing study}
\label{S-sec:powerdetails}

The experiment of Section~\ref{sec:power} of the main paper is built with two
aims: only an omnibus distance-based test should be able to detect the
alternative, and the exact test should sit near power $0.8$, where
differences between designs are visible. The experiment uses $p=20$, $m=250$ observations per group,
$199$ permutations, $\alpha=0.05$ and seed $20260806$. Power is estimated
from $500$ replications (standard error at most $0.022$), and size from
$300$ (standard error at most $0.029$). The alternative is a
scale mixture with \emph{matched mean and covariance},
\[
  X\sim N(0,I_p), \qquad Y = SZ,\quad Z\sim N(0,I_p),\quad
  S^2 = 1\pm c \text{ with probability } \tfrac12 \text{ each},
\]
where the scalar $S$ is drawn independently of $Z$. The constant $c\in[0,1)$ sets the distance
from the null hypothesis, and $c=0$ is the null itself. Then $\E Y=0$ and
$\Cov Y=I_p$ exactly, for every $c$. The alternative differs from the null
only in moments of order four and higher; for example
$\E Y_j^4=3(1+c^2)$ against $3$. A test aimed at means or covariances is
not designed to detect it, and an omnibus distance-based test is consistent
against it. We calibrate $c=0.648$ so that the exact $O(m^2)$
test sits near power $0.8$. The design is the library entry at
$n=20,40,80$; at $n=5,10,160$ it is the lowest-energy of the closed forms of
Section~\ref{sec:algorithm} and Algorithm~\ref{alg:energy} ($4$ restarts of
$1800$ steps, seed $0$). The i.i.d.\ directions
are drawn afresh in every replication. The number of directions needed to
reach $95\%$ of the exact test's power is undefined here, because the
projected test levels off at $0.750$ against a threshold of $0.754$, so the
main paper reports the matched-power ratio instead; the remaining gap, $0.794$
against $0.750$, is about $1.7$ standard errors.

Table~\ref{S-tab:power} reports the outcome that Section~\ref{sec:power} of
the main paper summarizes; the design dominates at every budget. Its size is
within Monte Carlo error of the nominal level at every $n$ but one. At $n=20$
it is $0.020$, about $2.4$ standard errors below $0.05$ over $300$
replications. The $p$-value is $(1+\#\{\text{permuted statistics}\ge
\text{observed}\})/200$, so by Proposition~\ref{prop:validity} each test
has level $0.05$, exactly up to ties. The only ties come from the
complementary split, which gives the same statistic and which a random
permutation hits with negligible probability. If the level is exactly
$0.05$, the chance that one size deviates from $0.05$ this far, in either
direction, is $0.023$. The six sizes use independent data (seed
$20260806+500+n$), so the chance that at least one of them does is about
$13\%$.

\begin{figure}[htbp]
\centering
\includegraphics[width=0.62\textwidth]{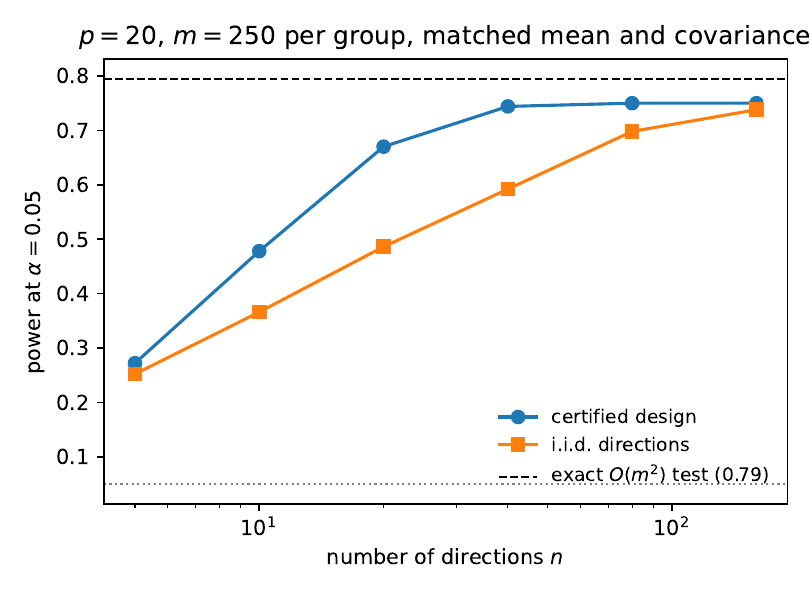}
\caption{Power of the two-sample energy test against the number of
directions $n$ (logarithmic axis), for the certified design and for i.i.d.\
directions; the dashed line is the exact $O(m^2)$ test. The design's power
levels off from $n=40$, for the reason given in Section~\ref{sec:decomp} of
the main paper. The values are those of Table~\ref{S-tab:power}.}
\label{S-fig:power}
\end{figure}

\begin{table}[htbp]
\centering
\caption{Power of the two-sample energy test against the number of directions,
at $p=20$, $m=250$ per group. The exact $O(m^2)$ test has power $0.794$ and
size $0.054$. Standard error at most $0.022$ on power and on the exact
test's size ($500$ replications), and $0.029$ on the size of the projected
tests ($300$ replications).}
\label{S-tab:power}
\begin{tabular}{rrrr}
\toprule
$n$ & certified design & i.i.d.\ directions & design size under $H_0$ \\
\midrule
$5$   & $0.272$ & $0.252$ & $0.043$ \\
$10$  & $0.478$ & $0.366$ & $0.053$ \\
$20$  & $0.670$ & $0.486$ & $0.020$ \\
$40$  & $0.744$ & $0.592$ & $0.050$ \\
$80$  & $0.750$ & $0.698$ & $0.043$ \\
$160$ & $0.750$ & $0.738$ & $0.033$ \\
\bottomrule
\end{tabular}
\end{table}

\subsection{The queueing validation study}
\label{S-sec:queuedetails}

\begin{figure}[htbp]
\centering
\includegraphics[width=0.62\textwidth]{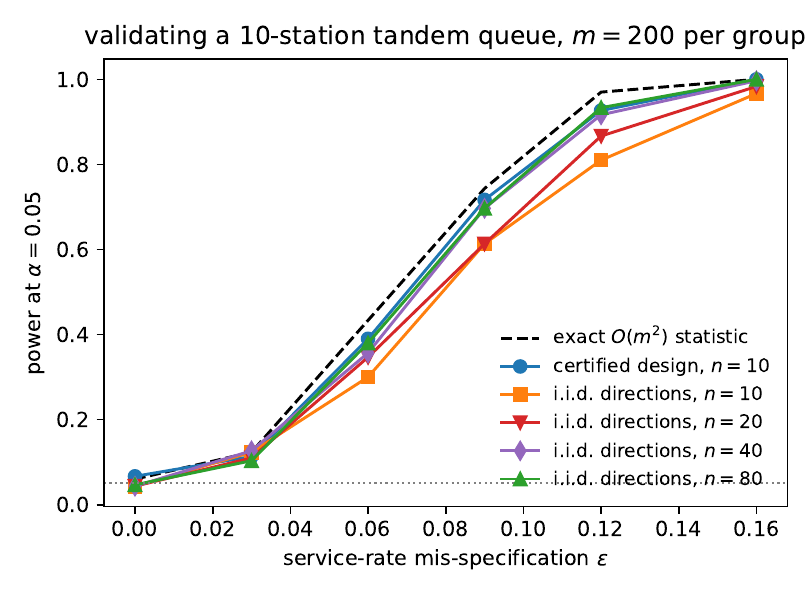}
\caption{Power against the service-rate misspecification $\varepsilon$ in the
queue validation study: the columns of Table~\ref{S-tab:validation}. Ten certified directions lie on the curves of $40$ and $80$ i.i.d.\
directions; $10$ and $20$ i.i.d.\ directions are visibly lower. The dotted
line is the nominal level $0.05$.}
\label{S-fig:validation}
\end{figure}

The real system of Section~\ref{sec:validation} of the main paper is a
tandem queue: $J=10$ stations in series, each with a single server, Poisson
arrivals to the first station and exponential service times at every
station, so that a job leaves station $j$ and joins the queue at station
$j+1$. The candidate model is the same queue with the service rate of the
first station multiplied by $1+\varepsilon$. The observation from one shift
is the vector of the largest sojourn time (waiting plus service) recorded at
each station during that shift, so $p=J=10$. The real system and the
candidate model are
both simulated in independent shifts: each shift begins empty and ends after
$60$ jobs have passed through the $J=10$ stations. Demand varies from
shift to shift: the arrival rate is drawn from a Gamma law with mean $1$ and
coefficient of variation $0.35$. Every station of the real system serves at
rate $1.25$, so the mean traffic intensity is $0.8$. The random demand couples the stations and makes the problem
genuinely multivariate. Without it, Burke's theorem (the departures from a
stationary queue with Poisson arrivals and exponential service are again
Poisson) makes the coordinates nearly independent, and a multivariate
statistic offers no advantage. The skewness of the output is $1.3$--$1.7$ per
station. The output has no usable parametric form, which is why a
nonparametric test is used. The test uses $199$ permutations,
nominal level $0.05$, $300$ replications (standard error at most $0.029$) and
seed $20260806$. The certified design is the library entry at
$(n,p)=(10,10)$, an orthonormal basis. The i.i.d.\ directions are drawn
afresh in every replication; every method uses the same simulated data at
each $\varepsilon$, so the columns of Table~\ref{S-tab:validation} are
directly comparable. Figure~\ref{S-fig:validation} plots them.

\begin{table}[htbp]
\centering
\small
\caption{Validating a ten-station tandem queue: probability of correctly
rejecting a model whose first service rate is wrong by $\varepsilon$, for the
exact test, ten certified directions, and $n=10$ to $80$ i.i.d.\ directions.
Nominal level $0.05$, $199$ permutations, $m=200$ shifts per group, $300$
replications (standard error at most $0.029$). The $\varepsilon=0$ row is the
size. Figure~\ref{S-fig:validation} plots these columns against $\varepsilon$.}
\label{S-tab:validation}
\setlength{\tabcolsep}{5pt}
\begin{tabular}{lrrrrrr}
\toprule
& & design & \multicolumn{4}{c}{i.i.d.\ directions} \\
\cmidrule(lr){4-7}
$\varepsilon$ & exact $O(m^2)$ & $n=10$ & $n=10$ & $n=20$ & $n=40$ & $n=80$ \\
\midrule
$0.00$ (size) & $0.060$ & $0.067$ & $0.043$ & $0.043$ & $0.043$ & $0.047$ \\
$0.03$ & $0.123$ & $0.113$ & $0.123$ & $0.110$ & $0.127$ & $0.103$ \\
$0.06$ & $0.433$ & $0.390$ & $0.300$ & $0.347$ & $0.357$ & $0.380$ \\
$0.09$ & $0.743$ & $0.717$ & $0.613$ & $0.613$ & $0.697$ & $0.697$ \\
$0.12$ & $0.970$ & $0.927$ & $0.810$ & $0.867$ & $0.917$ & $0.933$ \\
$0.16$ & $1.000$ & $1.000$ & $0.967$ & $0.983$ & $0.997$ & $1.000$ \\
\bottomrule
\end{tabular}
\end{table}

\paragraph{Cost as the sample grows.} Table~\ref{S-tab:validationcost} times one
complete permutation test, $199$ permutations included, on one core, on data
from the real system with $m$ shifts per group. The exact statistic costs
$O(m^2p)$ to build and $O(m^2)$ per permutation, the projected one
$O(nm(p+\log m))$ to build and $O(nm)$ per permutation, so the speed-up grows
roughly linearly in $m$.

\begin{table}[htbp]
\centering
\caption{Time for one complete permutation test ($199$ permutations) in the
queue validation study, against the number $m$ of shifts per group; ten
certified directions against the exact statistic, $p=10$, one core.}
\label{S-tab:validationcost}
\begin{tabular}{rrrr}
\toprule
$m$ per group & exact $O(m^2)$ & design, $n=10$ & speed-up \\
\midrule
$200$  & $16.7$\,ms  & $13.3$\,ms  & $1.3$ \\
$1000$ & $1.34$\,s   & $0.24$\,s   & $5.6$ \\
$4000$ & $39.0$\,s   & $1.20$\,s   & $32.5$ \\
\bottomrule
\end{tabular}
\end{table}

\begin{remark}[Why terminating replications, and not one long run]
Sojourn times \emph{within} a run are heavily autocorrelated. At traffic
intensity $0.8$, the lag-one
correlation exceeds $0.95$, and it is still $0.1$ at lag $100$. Consecutive
customers are therefore far from exchangeable. A permutation test applied to
them rejects with probability essentially one, even under its own null. That is a property of the
data, not of any design, and no choice of projection repairs it. Independent
terminating shifts make the permutation null exactly correct.
\end{remark}

\subsection{The pulsar study}
\label{S-sec:realdatadetails}

The data of Section~\ref{sec:realdata} of the main paper are the HTRU2 data
set of the UCI Machine Learning Repository \citep{lyon2015htru2}, released
under the CC BY 4.0 license; the software release includes a copy and checks
its SHA-256 checksum. The $17{,}898$ records are candidate signals from the
High Time Resolution Universe survey, observed with the Parkes radio
telescope, and each was checked by human annotators \citep{lyon2016fifty}:
$16{,}259$ are noise or radio-frequency interference and $1{,}639$ are
pulsars. The eight features are the mean, standard deviation, excess
kurtosis and skewness of the candidate's integrated pulse profile and of its
dispersion-measure signal-to-noise curve. Every feature is centered and
scaled to unit variance over all $17{,}898$ records. No record is removed.

\paragraph{Contamination test.} In each replication $400$ noise candidates
are drawn without replacement; the first $200$ form the clean sample. The
second sample consists of $200-k$ of the remaining noise candidates and $k$
pulsars drawn without replacement, with $k\sim\mathrm{Binomial}(200,\eta)$,
for $\eta\in\{0,0.05,0.10,0.15,0.20\}$. The tests use $199$ permutations,
nominal level $0.05$, $500$ replications (standard error at most $0.022$)
and seed $20261214+1000\eta$; at each $\eta$ every method sees the same
data. The certified design is the library entry at $(n,p)=(8,8)$, an
orthonormal basis; the i.i.d.\ directions are drawn afresh in every
replication. The design share at $\eta=0.15$ is estimated as in
Section~\ref{sec:decomp} of the main paper, from $200$ data sets, each
used by both kinds of directions with $50$ rotations apiece (seed
$20261214+7$). It is the design variance divided by the sum of the
sampling and design variances. The rotated estimator is unbiased for the
exact statistic, so the sampling variance is the variance of the exact
statistic over the data sets, $2.9\times10^{-3}$; computing it this way
avoids the upward bias of the variance of per-data-set means. The design
variance, the mean over data sets of the variance over rotations, is
$1.6\times10^{-4}$ for the design and $1.9\times10^{-3}$ for eight random
directions, so that the design shares are $5.3\%$ and $39.5\%$.

\paragraph{Distance between the populations.} The energy distance between
all noise and all pulsar candidates, $5.073$ for the standardized features,
is computed exactly, by summing all $1.6\times10^8$ interpoint distances in
blocks, in about $5$\,s. Each estimate uses one Haar rotation of the library
design at $n\in\{8,16,32\}$, $n$ fresh i.i.d.\ directions, or, at $n=16$
and $32$, a fresh union of $n/p$ independently rotated orthonormal bases
(orthogonal coupling), and $400$ estimates are made of each kind, with
seeds $20261214+100n$ (plus one for sliced $W_2^2$, plus $5000$ for
coupling). One estimate with eight design directions takes $0.016$\,s,
about $290$ times less than the exact computation. The data are held fixed,
so the spread of each estimator over its random directions is its whole
error; Table~\ref{tab:realdata} of the main paper reports the standard
deviation relative to the target. For sliced $W_2^2$, which has no closed
form, the target is estimated by the mean of the $400$ design estimates,
and serves only to normalize. The variance ratios between i.i.d.\ and
design directions are $15.0$, $15.8$ and $37.5$ for the energy distance,
against $9.0$, $11.3$ and $18.5$ for the surrogate norm in the library, and
$366$, $507$ and $1116$ for sliced $W_2^2$, at $n=8$, $16$ and $32$. Between
coupling and the design they are $1.36$ and $2.54$ for the energy distance
and $1.32$ and $3.55$ for sliced $W_2^2$, at $n=16$ and $32$. The mean of
the design estimates of the energy distance is within about one standard
error of the exact value at each $n$.

\subsection{The sliced Wasserstein study}
\label{S-sec:sliceddetails}

\paragraph{A distribution and its translate.}
Simulation confirms the predictions of Section~\ref{sec:certother} of the
main paper. For sliced $W_1$ (instance I-2), the check simulates $600$
rotations of an orthonormal design (seed $11$). The data are a $20\,000$-point sample
from $N(0,I_p)$ and its translate by the first standard basis vector
$\delta=e_1$, at $p=3$ and $p=10$. The ratio of the simulated variance of
the estimator to the prediction \eqref{eq:var} is $1.09$ at $p=3$ and $1.01$
at $p=10$, both within the Monte Carlo error of the check, so sliced $W_1$
behaves exactly like the energy distance. For sliced $W_2$ (instance I-3),
Table~\ref{S-tab:sliced} reports the relative root mean squared error over
$4000$ draws (seed $3$). A union of $n/p$ rotated orthonormal bases has relative root
mean squared error below $10^{-15}$ at every $(n,p)$ from $(5,5)$ to
$(100,50)$; at $n=p$ a single orthonormal basis is already exact. The table
also reports $n=2p$, because that is where the library entry, optimized for
$\Phi$, can differ from a tight frame. It does: the entry at $n=2p$ is not
quite a tight frame at $p=10$, $20$ and $50$, yet its root mean squared
error is still $350$ to $720$ times smaller than that of random
directions.

\begin{table}[htbp]
\centering
\caption{Relative root mean squared error (RMSE) of the sliced-$W_2$ estimator
between a distribution and its translate, over $4000$ draws. An \emph{algebraic} tight frame,
a union of $n/p$ rotated orthonormal bases, is exact to machine precision.
The library entry instead minimizes the energy of $\Phi$, and need not be a
tight frame (Section~\ref{sec:certother} of the main paper); this is visible
at $n=2p$ once $p\ge10$. At $n=p$, not shown, both designs are orthonormal bases and exact
to machine precision. The i.i.d.\ column matches $\sqrt{2(p-1)/((p+2)n)}$ to within about
$2\%$, the Monte Carlo error of $4000$ draws.}
\label{S-tab:sliced}
\begin{tabular}{rrrrr}
\toprule
$p$ & $n$ & algebraic tight frame & $\Phi$-optimal library entry & i.i.d. \\
\midrule
$5$  & $10$  & $4.0\times10^{-16}$ & $1.4\times10^{-15}$ & $0.340$ \\
$10$ & $20$  & $3.8\times10^{-16}$ & $7.9\times10^{-4}$   & $0.277$ \\
$20$ & $40$  & $3.7\times10^{-16}$ & $4.0\times10^{-4}$   & $0.208$ \\
$50$ & $100$ & $3.3\times10^{-16}$ & $1.9\times10^{-4}$   & $0.134$ \\
\bottomrule
\end{tabular}
\end{table}

\paragraph{Gaussians with unequal covariances.}
For Table~\ref{S-tab:slicedgen} we take $F=N(\mu_1,\Sigma_1)$ and
$G=N(\mu_2,\Sigma_2)$, with $\Sigma_1=I$ and $\Sigma_2=I+0.6\,AA^\top$. Here
$I=I_p$, and $A$ is a $p\times p$ matrix with i.i.d.\ $N(0,1/p)$ entries.
This gives $\Sigma_2$ a spectrum spread over roughly $[1,3.4]$. The mean
difference $\delta=\mu_1-\mu_2$ is a vector with i.i.d.\ $N(0,1/p)$ entries,
drawn once per $p$. The integrand is \eqref{eq:sw2gauss}. The reference value
$T$ is computed by Monte Carlo from $4\times10^6$ directions. Variances are
simulated directly, for the reason given in the caption of
Table~\ref{S-tab:slicedgen}.

\paragraph{Why the gains are large here, and when they are not.} By
Theorem~\ref{thm:transfer} of the main paper, a design with $M_2=0$ removes
the degree-two part of the variance of the integrand, so its residual
variance is governed by the share of $\Var_\sigma(h)$ in degrees four and
higher. We estimate that share by a least-squares fit of $h$ on the
quadratic monomials $u_iu_j$, which span degrees $0$ and $2$ on the sphere,
over $4\times10^5$ uniform directions (seed $99$). It is $7.6\times10^{-4}$,
$1.4\times10^{-2}$ and $9.3\times10^{-3}$ at $p=5$, $10$ and $20$, which
is why the gains in Table~\ref{S-tab:slicedgen} are so large. Smoothness of
$u\mapsto\sqrt{u^\top\Sigma u}$ alone does not imply this. At $p=2$, with
equal means, $\Sigma_1=\mathrm{diag}(1+\varepsilon,1-\varepsilon)$ and
$\Sigma_2=\mathrm{diag}(1-\varepsilon,1+\varepsilon)$, the integrand is
$h(\theta)=2-2\sqrt{1-\varepsilon^2\cos^22\theta}
=\tfrac{\varepsilon^2}{2}(1+\cos4\theta)+O(\varepsilon^4)$, whose leading
nonconstant harmonic has degree four. Then $h(\theta+\pi/2)=h(\theta)$, so
two orthogonal directions give the same value twice, and an orthonormal
basis has twice the variance of two i.i.d.\ directions.

\begin{table}[htbp]
\centering
\caption{Sliced $W_2$ between Gaussians with unequal covariances. Variances are
simulated directly ($20\,000$ rotations). The kernel-based evaluation is a
difference of quantities of size $T^2$, and loses all of its digits at these
magnitudes. ``Certified bound'' is the variance lower bound from a lower
envelope of the estimated kernel, three Monte Carlo standard errors below the
estimate. At this accuracy of the kernel it reduces to $\Var_Q\ge0$.}
\label{S-tab:slicedgen}
\begin{tabular}{rrrrrl}
\toprule
$p$ & $n$ & $\Var$ design & $\Var$ i.i.d. & gain & certified bound \\
\midrule
$5$  & $5$  & $7.25\times10^{-6}$ & $6.40\times10^{-3}$ & $883\pm47$   & $\Var_Q\ge0$ \\
$5$  & $10$ & $1.65\times10^{-6}$ & $3.24\times10^{-3}$ & $1969\pm114$ & $\Var_Q\ge0$ \\
$10$ & $10$ & $7.90\times10^{-6}$ & $4.32\times10^{-4}$ & $54.7\pm2.1$ & $\Var_Q\ge0$ \\
$10$ & $20$ & $2.97\times10^{-6}$ & $2.04\times10^{-4}$ & $68.7\pm2.7$ & $\Var_Q\ge0$ \\
$20$ & $20$ & $2.35\times10^{-6}$ & $2.14\times10^{-4}$ & $91.1\pm1.7$ & $\Var_Q\ge0$ \\
$20$ & $40$ & $1.04\times10^{-6}$ & $1.05\times10^{-4}$ & $102\pm2$    & $\Var_Q\ge0$ \\
\bottomrule
\end{tabular}
\end{table}

\paragraph{Certifying an estimated kernel.}
A Delsarte--Yudin bound computed against the \emph{point estimate} of a
simulated kernel is not a bound on the true problem, and can exceed the
achieved variance. We therefore impose (C1) of Theorem~\ref{thm:dy} against a
\emph{lower} envelope of the estimated kernel, three Monte Carlo standard
errors below the estimate, and evaluate the achieved energy against the
matching upper envelope. This is a heuristic safeguard, not a confidence
statement. The envelope is pointwise, not simultaneous over the grid or
between grid points, and $K(1)$ and $T$ are themselves estimated; a rigorous
version would need a simultaneous confidence band and would carry the error
in $K(1)$ and $T$ into the variance bound. Here the question does not
arise. The achieved variance (of order $10^{-6}$) is far below the accuracy
to which the kernel is estimated (about $10^{-3}$ relative), so the bound
reduces to $\Var_Q\ge0$, which holds regardless. An informative certificate
for simulated kernels is left open.

\subsection{The variance decomposition}
\label{S-sec:decompdetails}

Table~\ref{S-tab:decomp} gives the decomposition of Section~\ref{sec:decomp}
of the main paper for the two-sample testing and queue validation studies.
For each $n$, $120$ independent data sets are drawn in the setting of
each study, and the statistic is computed under $300$ rotations of each
(seed $4242+n$); the design term is the mean of the $120$ variances over
rotations, and the sampling term is the variance of the $120$ means over
rotations minus the design term divided by $300$, which removes the
upward bias of a mean over finitely many rotations. The i.i.d.\
directions are drawn afresh for every rotation.

\begin{table}[htbp]
\centering
\small
\caption{Decomposition \eqref{eq:decomp} of the variance of the projected
statistic. ``Design share'' is the fraction of total variance a design is in a
position to remove. ``Realized'' is the variance ratio between $n$ i.i.d.\
directions and the certified design \emph{on the statistic}, measured on common
data; ``norm'' is the ratio \eqref{eq:var} gives for the surrogate norm (the
figure the library records, where the entry exists).}
\label{S-tab:decomp}
\begin{tabular}{lrrrr}
\toprule
setting & $n$ & design share & realized ratio & norm ratio \\
\midrule
two-sample test          & $10$ & $46.4\%$ & $1.50$  & $1.72$ \\
($p=20$, $m=250$)        & $20$ & $20.2\%$ & $3.57$  & $8.43$ \\
                         & $40$ & $12.9\%$ & $3.63$  & $9.03$ \\
                         & $80$ & $4.6\%$  & $4.20$  & $10.17$ \\
\addlinespace
queue validation         & $10$ & $4.9\%$  & $17.17$ & $8.81$ \\
($p=10$, $m=200$)        & $20$ & $1.8\%$  & $22.61$ & $10.40$ \\
                         & $40$ & $0.7\%$  & $31.63$ & $14.34$ \\
                         & $80$ & $0.1\%$  & $71.27$ & $25.58$ \\
\bottomrule
\end{tabular}
\end{table}

\subsection{Cost of one evaluation of the statistic}
\label{S-sec:timingdetails}

Against a fixed reference sample, one projected evaluation is up to $234$
times faster than the exact one, and the one-time setup takes $6.7$\,s
instead of about $13$ hours. We measure this on Gaussian data at $n=64$ and
$p=52$, the number of
process variables in the Tennessee Eastman benchmark for process monitoring
\citep{downs1974tennessee,rieth2017additional}. One window of $w=100$
observations is compared against a reference of size $m_0$, as in
monitoring, where the reference is fixed and the window moves. The two costs
per evaluation are equal at $m_0=10^3$ (about $4$\,ms); the speed-up is $4.8$
at $m_0=10^4$, $33$ at $10^5$ and $234$ at $10^6$, where one evaluation takes
$19.8$\,ms against $4.6$\,s. The term computed once from the reference sample matters more. At
$m_0=10^6$, the exact statistic's $\E\|X-X'\|$ over the reference, an
$O(m_0^2p)$ computation extrapolated from the measured rate, takes about
$13$ hours, against $6.7$\,s to sort the projected reference.

\section{Software}
\label{S-sec:software}

The method, the library and every experiment are released as an open-source
Python package. It contains the library of $99$ certified designs, with the
manifest of Section~\ref{S-sec:libentry} and a loader that returns the design
for a requested $(n,p)$ or the smallest stocked $n$ for a variance budget; the
estimator of Definition~\ref{def:estimator}, Algorithm~\ref{alg:energy}, the
closed-form constructions of Section~\ref{sec:algorithm}, and the three
certificate routes of Section~\ref{sec:certificate}, for $\Phi$ and for any
user-supplied integrand; verifiers that numerically check the closed forms
and certificates, including the equispaced design at $p=2$ for the $14$
values of $n$ reported; and a seeded script, with its output, per table and
figure.

\end{document}